\documentclass[a4paper,11pt]{article}
\usepackage{singlecolumn}
\hypersetup{hypertexnames=false}
\usepackage{graphicx}
\usepackage{float}
\usepackage{epstopdf}

\usepackage{placeins}
\usepackage{capt-of}
\usepackage{bm}

\renewcommand{\topfraction}{0.95}
\renewcommand{\bottomfraction}{0.95}
\renewcommand{\textfraction}{0.05}
\renewcommand{\floatpagefraction}{0.75}
\title{Low-temperature scaling of boundary entropy in the gapless XXZ chain}

\author[a,b,f,g]{Pei Sun,}
\author[c,b,f,g,1]{Yi Qiao,\note{Corresponding authors.}}
\author[d,e,b,1]{Junpeng Cao}
\author[c,f,b,g,1]{and Wen-Li Yang}

\affiliation[a]{School of Physics, Northwest University,
	Xi'an 710127, China}
\affiliation[b]{Peng Huanwu Center for Fundamental Theory,
	Xi'an 710127, China}
\affiliation[c]{Institute of Modern Physics, Northwest University,
	Xi'an 710127, China}
\affiliation[d]{Beijing National Laboratory for Condensed Matter Physics,
	Institute of Physics, Chinese Academy of Sciences,
	Beijing 100190, China}
\affiliation[e]{School of Physical Sciences,
	University of Chinese Academy of Sciences,
	Beijing 100049, China}
\affiliation[f]{Fundamental Discipline Research Center for Quantum Science
	and Technology of Shaanxi Province, Xian 710127, China}
\affiliation[g]{Shaanxi Key Laboratory for Theoretical Physics Frontiers,
	Xi'an 710127, China}

\emailAdd{sunpei@nwu.edu.cn}
\emailAdd{yiqiao@nwu.edu.cn}
\emailAdd{junpengcao@iphy.ac.cn}
\emailAdd{wlyang@nwu.edu.cn}

\abstract{
Low-temperature boundary entropy plays an important role in probing how boundary magnetic fields and impurities affect the thermodynamics of quantum spin chains. We construct an integrable open XXZ chain with boundary magnetic fields and an end impurity. Its exact finite-temperature free energy in the thermodynamic limit is expressed as the sum of the bulk contribution and contributions from the free ends, boundary magnetic fields, and impurity. In the homogeneous limit, we find that at low temperatures, rescaling temperature alone nearly collapses the boundary entropy curves for different weak transverse end fields at fixed anisotropy. The extracted temperature scale follows an approximate field-strength power law with an anisotropy-dependent exponent. The numerical results support a leading low-temperature correction proportional to $T$ for $\Delta<1/2$, to $T\ln(1/T)$ at $\Delta=1/2$, and to a fractional power of $T$ for $\Delta>1/2$. At zero boundary magnetic fields, the low-temperature impurity entropy curves for different couplings also nearly collapse under temperature rescaling.
}

\usepackage{chngcntr}
\counterwithin{equation}{section}
\renewcommand{\theequation}{\thesection.\arabic{equation}}
\begin{document}
\maketitle
\flushbottom

\section{Introduction}
\label{sec:introduction}
Boundaries can change the low-energy behavior of a critical quantum spin chain without modifying its bulk interactions~\cite{Alcaraz1987,Affleck1998}. At criticality, the boundary entropy depends on the boundary universality class~\cite{Cardy1989,AffleckLudwig1991,FriedanKonechny2004}, while the central charge enters the universal finite-size correction to the free energy~\cite{BloteCardyNightingale1986}. At the isotropic point, open ends give rise to a Curie-like boundary susceptibility even in the absence of magnetic impurities~\cite{FujimotoEggert2004}. Low-temperature studies of open XXZ chains have revealed both power-law and logarithmic corrections to boundary thermodynamic quantities~\cite{FujimotoEggert2004,FurusakiHikihara2004,SirkerBortz2006}. In the gapless XXZ chain, field theory shows that a transverse end field changes the boundary fixed point~\cite{Affleck1998}. Ground-state entanglement has also been used to study boundary entropy in quantum spin chains with boundary magnetic fields~\cite{Xavier2020}. The quantum transfer matrix yields an exact expression for the finite-temperature boundary free energy with general boundary magnetic fields and zero bulk magnetization~\cite{PozsgayRakos2018}. The boundary entropy follows from the temperature derivative of this free energy. Its zero-temperature limit characterizes the boundary fixed point. The leading low-temperature correction describes the approach to this limit. However, determining the form of this correction for a gapless XXZ chain in a transverse end field has remained an open question for years.

An impurity at the end of an open spin chain can also change its low-temperature thermodynamics. For example, the impurity coupling can change the residual entropy of an end impurity~\cite{ZhakenovKattelAndrei2025}. Several models of open spin chains with boundary impurities have been solved exactly by the Bethe ansatz~\cite{Wang1997,FrahmZvyagin1997,ChenWangPu1998,HuPu1998,Hou1999}. Depending on the impurity, the defect can heal or the chain can be effectively cut at low energies~\cite{EggertAffleck1992}. Related work has examined Kondo screening in spin chains~\cite{FurusakiHikihara1998,LaflorencieSorensenAffleck2008} and the thermodynamics of boundary impurities in anisotropic Heisenberg chains~\cite{Hou2001}. In the gapped antiferromagnetic XXZ chain, a spin-1/2 impurity at the end of the chain can interact with fractionalized spin-1/4 edge modes~\cite{KattelXXZ2025}. Even in the absence of an impurity, an open chain has a surface free energy~\cite{GohmannBortzFrahm2005}. The homogeneous open chain therefore provides a thermodynamic reference for identifying the impurity contribution.

Here we construct an integrable open spin-$\tfrac12$ XXZ chain with boundary magnetic fields and an impurity at the first site. Using the quantum transfer matrix, we derive the exact finite-temperature free energy of this model in the thermodynamic limit. The corrections due to the boundary magnetic fields are independent of the impurity coupling, and the impurity contribution is independent of the boundary magnetic fields. In the homogeneous limit, we find that, at fixed anisotropy, rescaling temperature alone brings the boundary entropy curves for different weak transverse end fields into near coincidence. The anisotropy governs both the field dependence of the resulting temperature scale and the form of the leading low-temperature entropy correction. At zero boundary magnetic fields, the exact decomposition isolates the impurity entropy. Its curves for different impurity couplings also nearly collapse under temperature rescaling.

The paper is organized as follows. Section 2 presents the model, its transfer-matrix construction, and the exact free-energy decomposition, together with the Fourier formulation for numerical calculations. In section 3, we investigate the low-temperature boundary entropy and its scaling behavior in the homogeneous chain with a transverse boundary magnetic field. Section 4 is devoted to the low-temperature entropy and scaling behavior of the boundary impurity. Concluding remarks are given in section 5. Details of the QTM eigenvalues, boundary-state overlaps, and contour representations are given in appendices A--C. Additional numerical results are presented in appendices D and E. The XX and XXX limits are discussed in appendix F.

\section{Exact free-energy decomposition}
\label{main:sec:exact}
\subsection{Hamiltonian and transfer matrix}

We consider an open spin-$\frac12$ XXZ chain with an impurity at the first site.
In the gapless regime, $0<\Delta=\cos\gamma<1$, the Hamiltonian reads
\begin{equation}\begin{aligned}
H={}&\sum_{j=3}^{L-1}\left[\sigma_j^x\sigma_{j+1}^x+\sigma_j^y\sigma_{j+1}^y
+\cos\gamma(\sigma_j^z\sigma_{j+1}^z-1)\right]\\
&+h_{x,L}\sigma_1^x+h_{z,L}\sigma_1^z+h_{x,R}\sigma_L^x+h_{z,R}\sigma_L^z\\
&+\frac{\sin^2\gamma}{\sin^2\gamma+\sinh^2\theta}
\left[\cosh\theta(\sigma_1^x\sigma_2^x+\sigma_1^y\sigma_2^y)
+\cos\gamma(\sigma_1^z\sigma_2^z-1)\right]\\
&+U_{12}^{\dagger}\left[\sigma_2^x\sigma_3^x+\sigma_2^y\sigma_3^y
+\cos\gamma(\sigma_2^z\sigma_3^z-1)\right]U_{12}.
\end{aligned}
\label{main:eq:hamiltonian}
\end{equation}
Here, $\sigma_j^\mu$ are Pauli matrices, $L\ge3$, and $\theta\in\mathbb R$ controls the impurity coupling.
The unitary operator $U_{12}$ is defined by
\begin{equation}
U_{12}=\frac{R_{12}(-\theta)P_{12}}{\sqrt{\sin^2\gamma+\sinh^2\theta}},
\qquad U_{12}^{\dagger}U_{12}=I.
\label{main:eq:unitary}
\end{equation}
Here $R_{12}(u)$ is the six-vertex $R$ matrix given in Eq.~\eqref{main:eq:r-matrix}, and $P_{12}$ exchanges spaces 1 and 2.
The boundary magnetic fields are parametrized as
\begin{equation}
h_{x,s}=\frac{\sin\gamma}{\sin\widetilde\alpha_s\cosh\beta_s},\qquad
h_{z,s}=\sin\gamma\cot\widetilde\alpha_s\tanh\beta_s,\qquad s=L,R.
\label{main:eq:fields}
\end{equation}
At $\theta=0$, Eq.~\eqref{main:eq:hamiltonian} reduces to the homogeneous open XXZ chain with boundary magnetic fields~\cite{Alcaraz1987,Cao2003,Nepomechie2004,Cao2013XXZ,KitanineMailletNiccoli2014}.

To construct the transfer matrix for the impurity chain, we start from the six-vertex $R$ matrix,
\begin{equation}
R(u)=\begin{pmatrix}
\sinh(u+i\gamma)&0&0&0\\
0&\sinh u&i\sin\gamma&0\\
0&i\sin\gamma&\sinh u&0\\
0&0&0&\sinh(u+i\gamma)
\end{pmatrix},
\label{main:eq:r-matrix}
\end{equation}
written in the basis $\{|\uparrow\uparrow\rangle,|\uparrow\downarrow\rangle,
|\downarrow\uparrow\rangle,|\downarrow\downarrow\rangle\}$.
The $R$ matrix satisfies the Yang--Baxter equation,
\begin{equation}
R_{12}(u-v)R_{13}(u)R_{23}(v)=R_{23}(v)R_{13}(u)R_{12}(u-v),
\label{main:eq:ybe}
\end{equation}
together with the regularity, unitarity, and crossing relations
\begin{equation}
\begin{aligned}
R_{12}(0)&=i\sin\gamma\,P_{12},\\
R_{12}(u)R_{21}(-u)&=-(\sin^2\gamma+\sinh^2u)I,\\
R_{12}(u)&=-\sigma_1^yR_{12}^{t_1}(-u-i\gamma)\sigma_1^y.
\end{aligned}
\label{main:eq:r-properties}
\end{equation}
Here $t_j$ denotes partial transposition in space $j$. The $R$ matrix also satisfies
\begin{equation}
R_{21}(u)=R_{12}(u)=R_{12}^{t_1t_2}(u).
\label{main:eq:pt-symmetry}
\end{equation}

The boundary interactions are encoded in the reflection matrices \cite{GhoshalZamolodchikov1994,DeVegaGonzalezRuiz1993,DeVegaGonzalezRuiz1994}
\begin{equation}
K^-(u)=K(u;\alpha_L,\beta_L),\qquad
K^+(u)=K(u+i\gamma;\alpha_R,\beta_R),
\label{main:eq:k-pm}
\end{equation}
where

\begin{equation}
K(u;\alpha,\beta)=\begin{pmatrix}
\begin{gathered}2[\sinh\alpha\cosh\beta\cosh u\\+\cosh\alpha\sinh\beta\sinh u]\end{gathered}&\sinh2u\\[6pt]
\sinh2u&\begin{gathered}2[\sinh\alpha\cosh\beta\cosh u\\-\cosh\alpha\sinh\beta\sinh u]\end{gathered}
\end{pmatrix},
\label{main:eq:k-matrix}
\end{equation}
where $\alpha_s=i\widetilde\alpha_s$, $s=L,R$.

The boundary magnetic fields corresponding to these parameters are given by Eq.~\eqref{main:eq:fields}.
The matrix $K^-(u)$ satisfies the reflection equation \cite{Cherednik1984,Sklyanin1988},
\begin{equation}
R_{12}(u-v)K^-_1(u)R_{21}(u+v)K^-_2(v)
=K^-_2(v)R_{12}(u+v)K^-_1(u)R_{21}(u-v),
\label{main:eq:reflection}
\end{equation}
while $K^+(u)$ satisfies the corresponding dual reflection equation.

Introducing the inhomogeneity $\theta$ at the first site, we define
\begin{equation}
\begin{aligned}
T_0(u;\theta)&=R_{0L}(u)\cdots R_{02}(u)R_{01}(u-\theta),\\
\widehat T_0(u;\theta)&=R_{10}(u+\theta)R_{20}(u)\cdots R_{L0}(u).
\end{aligned}
\label{main:eq:monodromy}
\end{equation}
The double-row transfer matrix is given by \cite{Sklyanin1988}
\begin{equation}
t(u;\theta)=\operatorname{tr}_0\left[K_0^+(u)T_0(u;\theta)K_0^-(u)\widehat T_0(u;\theta)\right],
\label{main:eq:transfer}
\end{equation}
where 0 denotes the auxiliary spin-$\frac12$ space. The Yang--Baxter and reflection equations imply
\begin{equation}
[t(u;\theta),t(v;\theta)]=0.
\label{main:eq:commuting}
\end{equation}

Using the regularity and unitarity relations, together with $K^-(0)=2\sinh\alpha_L\cosh\beta_L\,I$, we obtain
\begin{equation}
t(0;\theta)=2\sinh\alpha_L\cosh\beta_L(i\sin\gamma)^{2L-2}
\times\sinh(i\gamma-\theta)\sinh(i\gamma+\theta)\operatorname{tr}K^+(0)\,I,
\label{main:eq:t-zero}
\end{equation}
where
\begin{equation}
\operatorname{tr}K^+(0)=4\sinh\alpha_R\cosh\beta_R\cos\gamma.
\label{main:eq:k-trace}
\end{equation}
The Hamiltonian in Eq.~\eqref{main:eq:hamiltonian} follows from the logarithmic derivative of the transfer matrix through
\begin{equation}
H=U_{12}^{\dagger}\Bigg[{}
i\sin\gamma\,t(0;\theta)^{-1}
\left.\frac{\partial t(u;\theta)}{\partial u}\right|_{u=0}
-2L\cos\gamma+\frac{1}{\cos\gamma}
+\frac{2\cos\gamma\,\sinh^2\theta}{\sin^2\gamma+\sinh^2\theta}
\Bigg]U_{12}.
\label{main:eq:log-derivative}
\end{equation}
The additive terms fix the energy normalization of the Hamiltonian. For real $\theta$, $U_{12}$ is unitary, so the transformation
preserves the spectrum and the partition function.

\subsection{Quantum transfer matrix}
For a chain of length $L$ at temperature $T$, the partition function is
\begin{equation}
Z=\operatorname{Tr}e^{-H/T}=e^{-F/T}.
\label{main:eq:partition}
\end{equation}
Using Eq.~\eqref{main:eq:log-derivative} and the invariance of the trace under unitary transformations, we obtain the Trotter representation
\begin{equation}
Z=\exp\left[\frac{2L\cos\gamma}{T}-\frac1{T\cos\gamma}
-\frac{2\cos\gamma\sinh^2\theta}{T(\sin^2\gamma+\sinh^2\theta)}\right]
\times\lim_{N\to\infty}\frac{\overline Z(N,L;\theta)}{[t(0;\theta)]^N},
\label{main:eq:trotter}
\end{equation}
where $t(0;\theta)$ in the denominator denotes the scalar coefficient of the identity in Eq.~\eqref{main:eq:t-zero}, and
\begin{equation}
\overline Z(N,L;\theta)=\operatorname{Tr}[t(-\omega;\theta)]^N,\qquad
\omega=\frac{i\sin\gamma}{NT}.
\label{main:eq:zbar}
\end{equation}
Throughout, the Trotter number $N$ is taken to be even.

To evaluate the partition function in the thermodynamic limit, we introduce the quantum transfer matrix \cite{GohmannBortzFrahm2005,Klumper1993,SuzukiInoue1987}.
Its monodromy matrix is
\begin{equation}
T_{\mathrm{QTM},0}(u)={}R_{2N,0}(u-i\gamma+\omega)R_{2N-1,0}(u-\omega)\cdots
\times R_{2,0}(u-i\gamma+\omega)R_{1,0}(u-\omega),
\label{main:eq:qtm-monodromy}
\end{equation}
and
\begin{equation}
t_{\mathrm{QTM}}(u)=\operatorname{tr}_0T_{\mathrm{QTM},0}(u).
\label{main:eq:qtm}
\end{equation}
Using the crossing relation and rearranging the vertex weights under the trace, we obtain
\begin{equation}
\overline Z(N,L;\theta)=\langle\Psi_+(\omega)|
t_{\mathrm{QTM}}^{L-1}(0)t_{\mathrm{QTM}}(-\theta)|\Psi_-(\omega)\rangle.
\label{main:eq:rotated-partition}
\end{equation}
The boundary states are tensor products of two-site states,
\begin{equation}
|\Psi_-(\omega)\rangle=\bigotimes_{j=1}^{N}|\psi_-(\omega)\rangle,
\qquad
\langle\Psi_+(\omega)|=\bigotimes_{j=1}^{N}\langle\psi_+(\omega)|,
\label{main:eq:boundary-products}
\end{equation}
where the two-site states are defined by
\begin{equation}
\begin{aligned}
|\psi_-(\omega)\rangle&=\sum_{\mu,\nu=\uparrow,\downarrow}
[K^+(-\omega)\sigma^y]_{\mu\nu}|\nu\rangle\otimes|\mu\rangle,\\
\langle\psi_+(\omega)|&=\sum_{\mu,\nu=\uparrow,\downarrow}
[\sigma^yK^-(-\omega)]_{\nu\mu}\langle\nu|\otimes\langle\mu|.
\end{aligned}
\label{main:eq:boundary-pairs}
\end{equation}
These states are not normalized to unity; instead,
\begin{equation}
\langle\Psi_+(\omega)|\Psi_-(\omega)\rangle
=\left\{\operatorname{tr}[K^+(-\omega)K^-(-\omega)]\right\}^{N}.
\label{main:eq:boundary-normalization}
\end{equation}

The quantum transfer matrices commute for different spectral parameters and admit common left and right eigenvectors,
\begin{equation}
\begin{aligned}
t_{\mathrm{QTM}}(u)|\Psi_j\rangle&=\Lambda_j(u)|\Psi_j\rangle,\\
\langle\widetilde\Psi_j|t_{\mathrm{QTM}}(u)&=\Lambda_j(u)\langle\widetilde\Psi_j|.
\end{aligned}
\label{main:eq:qtm-eigenvectors}
\end{equation}
Inserting a complete set of these eigenvectors into Eq.~\eqref{main:eq:rotated-partition} yields
\begin{equation}
\overline Z(N,L;\theta)=\sum_j\Lambda_j(0)^{L-1}\Lambda_j(-\theta)
\frac{\langle\Psi_+(\omega)|\Psi_j\rangle\langle\widetilde\Psi_j|\Psi_-(\omega)\rangle}{\langle\widetilde\Psi_j|\Psi_j\rangle}.
\label{main:eq:qtm-spectral-sum}
\end{equation}
At finite temperature, the dominant eigenvalue $\Lambda_0(0)$ determines the thermodynamic limit. Consequently,
\begin{equation}
\overline Z(N,L;\theta)=\Lambda_0(0)^{L-1}\Lambda_0(-\theta)
\frac{\langle\Psi_+(\omega)|\Psi_0\rangle\langle\widetilde\Psi_0|\Psi_-(\omega)\rangle}{\langle\widetilde\Psi_0|\Psi_0\rangle}
\left[1+O(e^{-\kappa L})\right],
\label{main:eq:qtm-dominant}
\end{equation}
where $\kappa>0$ is determined by the ratio of the subleading and dominant QTM eigenvalues.
Here $\Lambda_0(-\theta)$ is the eigenvalue of $t_{\mathrm{QTM}}(-\theta)$ on the dominant eigenstate of $t_{\mathrm{QTM}}(0)$.

The free energy is decomposed as
\begin{equation}
F=(L-1)f+F_{B,L}+F_{B,R}+F_\theta+o(1),
\label{main:eq:free-energy-split}
\end{equation}
where $f$ is the bulk free energy per site, $F_{B,L}$ and $F_{B,R}$ are the single-boundary free energies independent of $\theta$,
and $F_\theta$ is the impurity contribution. The bulk contribution is
\begin{equation}
f=-2\cos\gamma-T\lim_{N\to\infty}\ln\frac{\Lambda_0(0)}{(i\sin\gamma)^{2N}}.
\label{main:eq:bulk-free-energy}
\end{equation}

Combining Eqs.~\eqref{main:eq:t-zero}, \eqref{main:eq:trotter}, and \eqref{main:eq:qtm-dominant}, we obtain
\begin{equation}
\begin{aligned}
&e^{-(F_{B,L}+F_{B,R}+F_\theta)/T}
={}\exp\left[\frac{2\cos\gamma\sin^2\gamma}{T(\sin^2\gamma+\sinh^2\theta)}-\frac1{T\cos\gamma}\right]\\
&\times\lim_{N\to\infty}\Bigg[
\tfrac{\Lambda_0(-\theta)}{[2\sinh\alpha_L\cosh\beta_L\operatorname{tr}K^+(0)
\sinh(i\gamma-\theta)\sinh(i\gamma+\theta)]^N}\times
\tfrac{\langle\Psi_+(\omega)|\Psi_0\rangle\langle\widetilde\Psi_0|\Psi_-(\omega)\rangle}
{\langle\widetilde\Psi_0|\Psi_0\rangle}\Bigg].
\end{aligned}
\label{main:eq:boundary-free-energy-qtm}
\end{equation}
The boundary magnetic fields enter through the boundary-state overlaps and the normalization factors from $K^\pm$. The impurity parameter enters through $\Lambda_0(-\theta)$ and the scalar prefactors in Eq.~\eqref{main:eq:boundary-free-energy-qtm}. The QTM itself is independent of $\theta$, allowing the boundary and
impurity contributions to be evaluated separately.

\subsection{Boundary free energy and entropy}

The two boundary contributions can be written as
\begin{equation}
F_{B,L}=F_{\mathrm{open}}+F_{{\mathrm{field}},L},\qquad
F_{B,R}=F_{\mathrm{open}}+F_{{\mathrm{field}},R}.
\label{main:eq:boundary-field-split}
\end{equation}
Substituting the boundary-state overlaps into the QTM representation, we express the boundary contribution in terms of products over Bethe roots and a determinant ratio. Converting the products into contour integrals and taking the Trotter limit, we obtain the following free-energy contributions. Details are given in appendices~\ref{supp:contents:2}--\ref{supp:contents:4}~\cite{PozsgayRakos2018}. The contribution from a free end is
\begin{equation}
\frac{F_{\mathrm{open}}}{T}={}\frac12\ln2
-\frac12\ln\frac{\det(1-\widehat H^+)}{\det(1-\widehat H^-)}
-\oint_{\mathcal C}\frac{dv}{2\pi i}
[\coth(2v)+\coth(2v+i\gamma)-\tanh v]\ln[1+\mathfrak a(v)].
\label{main:eq:free-end-free-energy}
\end{equation}
The correction due to the boundary magnetic field is
\begin{equation}\begin{aligned}
\frac{F_{{\mathrm{field}},s}}T={}&
-\delta_{-\alpha_s}\ln[1+\mathfrak a(-\alpha_s)]
-\delta_{-\beta_s-i\pi/2}\ln[1+\mathfrak a(-\beta_s-i\pi/2)]\\
&+\oint_{\mathcal C}\frac{dv}{2\pi i}
[\coth(v+\alpha_s)+\tanh(v+\beta_s)-\tanh v]\ln[1+\mathfrak a(v)]\\
&+\frac{i\sin\gamma}{T}(\coth\alpha_s+\tanh\beta_s),\qquad s=L,R.
\end{aligned}
\label{main:eq:field-free-energy}
\end{equation}
The free-boundary limit, $\alpha_s=i\pi/2$ and $\beta_s\to+\infty$, gives $F_{{\mathrm{field}},s}=0$.
For real $\theta$, the impurity contribution is
\begin{equation}
F_\theta=-T\oint_{\mathcal C}\frac{dv}{2\pi i}
\frac{i\sin\gamma}{\sinh(v+\theta)\sinh(v+\theta+i\gamma)}\ln[1+\mathfrak a(v)].
\label{main:eq:impurity-free-energy}
\end{equation}
Here the auxiliary function $\mathfrak a$ satisfies the nonlinear integral equation
\begin{equation}\ln\mathfrak a(u)
={}\frac{2\sin^2\gamma}{T\sinh u\,\sinh(u+i\gamma)}
+\oint_{\mathcal C}\frac{dv}{2\pi i}\,
\varphi(u-v)\ln[1+\mathfrak a(v)],
\label{main:eq:contour-nlie}
\end{equation}
with the kernel
\begin{equation}
\varphi(u)=-\frac{i\sin2\gamma}{\sinh(u+i\gamma)\sinh(u-i\gamma)}.
\end{equation}
The counterclockwise contour $\mathcal C$ encloses the real axis, with horizontal branches at $\operatorname{Im}v=\pm c$, where $0<c<\gamma/2$. In the boundary-field contribution, $\delta_z=1$ if an $i\pi$-periodic image of $z$ lies inside $\mathcal C$, and zero otherwise. No singularity lies on the contour.

The integral operators $\widehat H^\pm$ act as
\begin{equation}
(\widehat H^\pm g)(x)=\oint_{\mathcal C}\frac{dv}{2\pi i}
\frac{\mathfrak a(v)}{1+\mathfrak a(v)}
\frac{\varphi(x-v)\pm\varphi(x+v)}{2}\,g(v).
\label{main:eq:fredholm-operators}
\end{equation}

The single-boundary entropies and impurity entropy are defined by
\begin{equation}
S_{B,L}=-\frac{\partial F_{B,L}}{\partial T},\qquad
S_{B,R}=-\frac{\partial F_{B,R}}{\partial T},\qquad
S_\theta=-\frac{\partial F_\theta}{\partial T}.
\label{main:eq:entropy-definitions}
\end{equation}
The boundary entropy separates into contributions from a free end and the boundary magnetic field,
\begin{equation}\begin{gathered}
S_{B,s}=S_{\mathrm{open}}+S_{{\mathrm{field}},s},\qquad s=L,R,\\
S_{\mathrm{open}}=-\frac{\partial F_{\mathrm{open}}}{\partial T},\qquad
S_{{\mathrm{field}},s}=-\frac{\partial F_{{\mathrm{field}},s}}{\partial T}.
\end{gathered}
\label{main:eq:boundary-entropy-split}
\end{equation}
For real $\theta$, the impurity entropy can be evaluated as
\begin{equation}
S_\theta=\oint_{\mathcal C}\frac{dv}{2\pi i}
\frac{i\sin\gamma}{\sinh(v+\theta)\sinh(v+\theta+i\gamma)}
\left[\ln(1+\mathfrak a(v))+\frac{T\,\partial_T\mathfrak a(v)}{1+\mathfrak a(v)}\right].
\label{main:eq:impurity-entropy-integral}
\end{equation}
All temperature derivatives are taken at fixed $\gamma$, $\theta$, $\widetilde\alpha_L$, $\beta_L$, $\widetilde\alpha_R$, and $\beta_R$,
with the contour held fixed within the corresponding analytic domain.

The field corrections are independent of the impurity coupling $\theta$, while $F_\theta$ is independent of the boundary magnetic fields. This additivity holds even when the left boundary field acts directly on the impurity.

An analytical treatment of the Fredholm determinants in eq.~\eqref{main:eq:free-end-free-energy} at low temperatures is nontrivial. We therefore turn to numerical evaluation of the boundary free energy.

\subsection{Fourier formulation and numerical evaluation}

The contour equation can be recast as two coupled nonlinear integral equations on the real axis~\cite{Klumper1993,Klumper2005}. We introduce the auxiliary functions
\begin{equation}
b(x)=\mathfrak a(x+i\gamma/2),\qquad \bar b(x)=\mathfrak a^{-1}(x-i\gamma/2),\qquad x\in\mathbb R.
\label{main:boundary:eq:b-definitions}
\end{equation}
The coupled equations read
\begin{equation}
\ln b(x)=-\frac{2\pi\sin\gamma}{T\gamma\cosh(\pi x/\gamma)}+(K*\ln B)(x)-(K*\ln\bar B)(x+i\gamma-i0),
\label{main:boundary:eq:b-iteration}
\end{equation}
\begin{equation}
\ln\bar b(x)=-\frac{2\pi\sin\gamma}{T\gamma\cosh(\pi x/\gamma)}+(K*\ln\bar B)(x)-(K*\ln B)(x-i\gamma+i0),
\label{main:boundary:eq:bbar-iteration}
\end{equation}
with
\begin{equation}
B(x)=1+b(x),\qquad \bar B(x)=1+\bar b(x).
\label{main:boundary:eq:B-definitions}
\end{equation}
The kernel and convolution are defined by
\begin{equation}
K(x)=\frac{1}{2\pi}\int_{-\infty}^{\infty}
\frac{\sinh[(\pi-2\gamma)k/2]}
{2\cosh(\gamma k/2)\sinh[(\pi-\gamma)k/2]}
e^{ikx}\,dk,
\label{main:boundary:eq:fourier-kernel}
\end{equation}
\begin{equation}
(K*f)(x)=\int_{-\infty}^{\infty}K(x-y)f(y)\,dy.
\label{main:boundary:eq:convolution}
\end{equation}
The shifted convolutions are understood as boundary limits,
\begin{equation}
(K*\ln\bar B)(x+i\gamma-i0)=\lim_{\epsilon\downarrow0}\int_{-\infty}^{\infty}K(x-y+i\gamma-i\epsilon)\ln\bar B(y)\,dy.
\label{main:boundary:eq:shifted-convolution}
\end{equation}
The coupled equations are solved iteratively using fast Fourier transforms. The resulting solutions, together with eq.~\eqref{main:eq:contour-nlie}, determine the auxiliary function required to evaluate the boundary free energy.

\section{Low-temperature boundary entropy of the homogeneous chain}
\label{sec:boundary-thermodynamics}

\label{boundary:sec:boundary-free-energy}
We now turn to the low-temperature boundary entropy of the homogeneous chain, using the formulation developed in section~\ref{main:sec:exact}. We set $\theta=0$ and apply a transverse magnetic field only at the left end. The right end is free, and the Hamiltonian is
\begin{equation}
H_0\!=\!\sum_{j=1}^{L-1}\bigl[\sigma_j^x\sigma_{j+1}^x+\sigma_j^y\sigma_{j+1}^y+\Delta(\sigma_j^z\sigma_{j+1}^z-1)\bigr]+h_x\sigma_1^x.
\label{boundary:eq:hamiltonian}
\end{equation}
We take the thermodynamic limit before the low-temperature limit. In the homogeneous limit, the free energy takes the form
\begin{equation}
F(L,T;0)=Lf(T)+F_{\mathrm{open}}(T)+F_B(T,h_x)+o(1).
\label{boundary:eq:free-energy-decomposition}
\end{equation}
Here $f$ is the bulk free energy per site~\cite{TakahashiSuzuki1972,Klumper1993}, $F_{\mathrm{open}}$ is the contribution of the field-free right end, and $F_B(T,h_x)=F_{\mathrm{open}}(T)+F_{\mathrm{field}}(T,h_x)$ is the contribution of the left end~\cite{PozsgayRakos2018}. We study its boundary entropy,
\begin{equation}
S_B(T,h_x)=-\left.\frac{\partial F_B(T,h_x)}{\partial T}\right|_{\gamma,h_x}.
\label{boundary:eq:boundary-entropy-definition}
\end{equation}

\label{boundary:sec:transverse-boundary}
Without loss of generality, we take $h_x\geq0$. For a purely transverse field, the boundary parameters $\alpha_L=i\widetilde\alpha$ and $\beta_L=\beta$ can be chosen as
\begin{equation}
(\widetilde\alpha,\beta)=
\left\{\begin{array}{@{}l@{\;}l@{}}
\bigl(\pi/2,\;\operatorname{arcosh}(\sin\gamma/h_x)\bigr),
&0<h_x\leq\sin\gamma,\\[4pt]
\bigl(\arcsin(\sin\gamma/h_x),\;0\bigr),
&h_x>\sin\gamma.
\end{array}\right.
\label{boundary:eq:transverse-parameters}
\end{equation}
The inverse functions are taken on their real principal branches. The two branches coincide at $h_x=\sin\gamma$, and the zero-field limit is recovered as $\widetilde\alpha=\pi/2$ and $\beta\to+\infty$.

The auxiliary functions and free-energy contributions are evaluated using the formulation in section~\ref{main:sec:exact}. The boundary free energy agrees with extrapolated exact-diagonalization results, and the Fourier and direct contour calculations give consistent boundary entropies. Comparisons with exact diagonalization and between Fourier and direct contour calculations are presented in appendices~\ref{supp:sec:ed-unequal-boundary-validation} and \ref{guide:d2}, respectively.

\label{boundary:sec:finite-temperature-benchmark}

\label{boundary:sec:low-temperature-results}
At zero temperature, the left boundary is free for $h_x=0$ and fixed for $h_x\ne0$. Its boundary entropy is~\cite{Affleck1998,Xavier2020}
\begin{equation}
S_B(0,h_x)\!=\!
\left\{\begin{array}{@{}l@{\;}l@{}}
-\dfrac14\ln\!\left[2\left(1-\dfrac{\gamma}{\pi}\right)\right],
&h_x=0,\\[6pt]
\dfrac14\ln\!\left[\dfrac{1-\gamma/\pi}{2}\right],
&h_x\ne0.
\end{array}\right.
\label{boundary:eq:zero-temperature-boundary-entropy}
\end{equation}
We next examine how the thermal correction $S_B(T,h_x)-S_B(0,h_x)$ depends on anisotropy and field strength. At zero field, the boundary entropy shows a weak temperature dependence in the low-temperature regime studied. For $h_x=0.02$, this dependence becomes more pronounced with increasing $\Delta$. Appendix~\ref{guide:d3} presents additional numerical results for the anisotropy dependence of the boundary entropy at zero and finite transverse fields.

\begin{figure*}[!t]
\centering
\includegraphics[width=\textwidth]{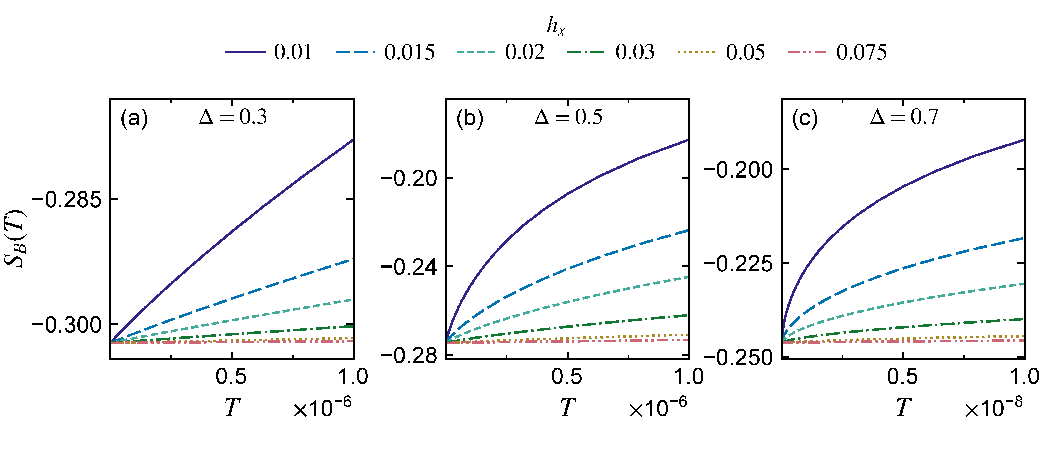}
\caption{Field dependence of the low-temperature boundary entropy. Lines show $S_B(T)$ obtained from the Fourier formulation for (a) $\Delta=0.3$, (b) $\Delta=0.5$, and (c) $\Delta=0.7$, at the six transverse fields $h_x$ indicated. The field acts only at the left end; the right end is free and $h_y=h_z=0$. At each anisotropy, weaker fields give larger thermal corrections to the common zero-temperature limit. The temperature windows are $10^{-10}\le T\le10^{-6}$ in (a),(b) and $10^{-12}\le T\le10^{-8}$ in (c). Both axes are linear; vertical ranges differ between panels.}
\label{boundary:fig:lowT-entropy-three-deltas}
\end{figure*}

At fixed anisotropy, the zero-temperature boundary entropy is independent of the strength of a nonzero transverse end field, but its thermal correction depends strongly on the field strength. Figure~\ref{boundary:fig:lowT-entropy-three-deltas} shows that weaker fields produce larger thermal corrections at fixed anisotropy and temperature. The correction is nearly linear in $T$ at $\Delta=0.3$, whereas pronounced curvature appears at $\Delta=0.5$ and $0.7$ over the temperature windows shown.

\begin{figure*}[!t]
\centering
\includegraphics[width=\textwidth]{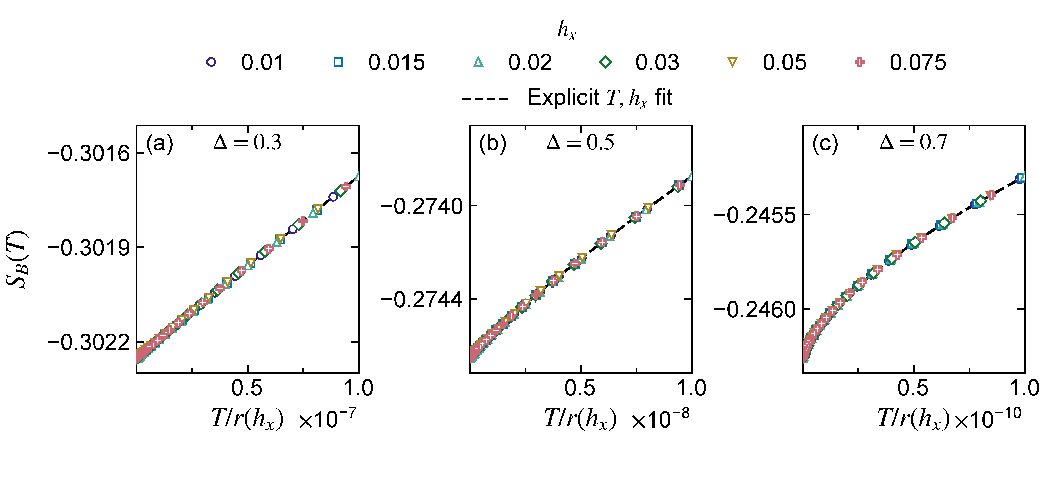}
\caption{Scaling collapse of the low-temperature boundary entropy for (a) $\Delta=0.3$, (b) $\Delta=0.5$, and (c) $\Delta=0.7$. Colored symbols show results from the Fourier formulation for the six transverse fields indicated, with $h_y=h_z=0$. The relative temperature scales $r(h_x)$ are determined separately for each field and normalized by $r(0.02)=1$. Black dashed curves show the fitted entropy, obtained by adding the thermal correction in Eq.~\eqref{boundary:eq:explicit-lowT-fits} to the zero-temperature value in Eq.~\eqref{boundary:eq:zero-temperature-boundary-entropy}, without additional fitting. Both axes are linear; axis ranges differ between panels.}
\label{boundary:fig:common-lowT-fits}
\end{figure*}

At fixed anisotropy, the boundary entropy curves for different weak transverse fields nearly collapse onto a single curve when plotted against $T/r(h_x)$ (figure~\ref{boundary:fig:common-lowT-fits}). With $r(0.02)=1$, the scale follows $r(h_x)\simeq(h_x/0.02)^\nu$ over $0.01\le h_x\le0.075$, with $\nu\simeq2.48,3.00,3.95$ for $\Delta=0.3,0.5,0.7$, respectively. We fix $S_B(0,h_x)$ to the nonzero-field value in Eq.~\eqref{boundary:eq:zero-temperature-boundary-entropy}. Absorbing the reference-field factors into $A$, $B$, and $C$, we obtain
\begin{equation}
S_B(T,h_x)-S_B(0,h_x)\simeq\begin{cases}
\displaystyle A\frac{T}{h_x^\nu}+B\frac{T^q}{h_x^{\nu q}},&\Delta=0.3,\\[7pt]
\displaystyle \frac{T}{h_x^\nu}\left[A\ln\!\left(\frac{h_x^\nu}{T}\right)+B\right],&\Delta=0.5,\\[7pt]
\displaystyle A\frac{T^q}{h_x^{\nu q}}+B\frac{T}{h_x^\nu}+C\frac{T^{2q}}{h_x^{2\nu q}},&\Delta=0.7.
\end{cases}
\label{boundary:eq:explicit-lowT-fits}
\end{equation}
The numerical results suggest that the leading correction is linear in temperature for $\Delta<1/2$ and follows a noninteger power of temperature for $\Delta>1/2$. At $\Delta=1/2$, the linear term is logarithmically enhanced. This distinction is consistent with numerical results for additional anisotropies presented in appendix~\ref{boundary:sec:additional-anisotropies}. Table~\ref{boundary:tab:explicit-lowT-coefficients} lists the fit parameters for Eq.~\eqref{boundary:eq:explicit-lowT-fits}. Over the temperature ranges shown in figure~\ref{boundary:fig:common-lowT-fits}, the maximum absolute deviation between the fit in Eq.~\eqref{boundary:eq:explicit-lowT-fits} and the numerical data is $1.9\times10^{-6}$. Details of the fitting procedure and temperature ranges are given in appendix~\ref{guide:d4}. Comparisons of the fitted and numerical entropies are presented in appendix~\ref{guide:d5}. The exact boundary free-energy expressions in the XX and XXX limits are given in appendix~\ref{supp:contents:9}.

\begin{table}[!t]
\centering
\normalsize
\setlength{\tabcolsep}{6pt}
\renewcommand{\arraystretch}{1.15}
\begin{tabular}{cccccc}
\hline
$\Delta$ & $A$ & $B$ & $C$ & $q$ & $\nu$\\
\hline
$0.3$ & $0.3753470$ & $-0.2501179$ & --- & $1.3502$ & $2.482739$\\
$0.5$ & $0.08249546$ & $0.06554475$ & --- & --- & $3.002419$\\
$0.7$ & $0.1794981$ & $-0.1872800$ & $0.07510001$ & $0.67804$ & $3.953888$\\
\hline
\end{tabular}
\caption{Coefficients and exponents of the boundary-entropy fits in Eq.~\eqref{boundary:eq:explicit-lowT-fits} for the three anisotropies studied. The zero-temperature entropy is fixed by Eq.~\eqref{boundary:eq:zero-temperature-boundary-entropy}. A dash indicates a term or exponent not used in the corresponding expression.}
\label{boundary:tab:explicit-lowT-coefficients}
\end{table}

\label{boundary:sec:limiting-cases}

\section{Low-temperature boundary entropy with a boundary impurity}
\label{sec:impurity-boundary-thermodynamics}

We next set all boundary magnetic fields to zero, $h_x=h_y=h_z=0$, while retaining the impurity parameter $\theta$. For real $\theta$, the unitary transformation $H_{\mathrm{ex}}=U_{12}HU_{12}^{\dagger}$ gives a Hamiltonian with spin-exchanging interactions,
\begin{equation}
\begin{aligned}
H_{\mathrm{ex}}={}&\sum_{j=2}^{L-1}\Big[\sigma_j^x\sigma_{j+1}^x
+\sigma_j^y\sigma_{j+1}^y+\Delta(\sigma_j^z\sigma_{j+1}^z-1)\Big]\\
&+J_\perp(\sigma_1^x\sigma_2^x+\sigma_1^y\sigma_2^y)
+J_z(\sigma_1^z\sigma_2^z-1),
\end{aligned}
\label{eq:impurity-exchange-main}
\end{equation}
with the exchange couplings
\begin{equation}
J_\perp=\frac{\sin^2\gamma\cosh\theta}{\sin^2\gamma+\sinh^2\theta},
  J_z=\frac{\sin^2\gamma\cos\gamma}{\sin^2\gamma+\sinh^2\theta}.
\label{eq:impurity-real-couplings-main}
\end{equation}
The impurity bond is antiferromagnetic. Both exchange couplings decrease with increasing $|\theta|$ and vanish as $|\theta|\to\infty$. At $\theta=0$, $J_\perp=1$ and $J_z=\Delta$, and the homogeneous chain is recovered.

In the thermodynamic limit, the free energy and boundary entropy can be written as
\begin{equation}
\begin{aligned}
F_L(T;\theta)\!&=\!(L-1)f+F_{\mathrm{open}}+F_B^\theta+o(1),\\
S_B^\theta(T)\!&=\!S_{\mathrm{open}}(T)+S_\theta(T;\theta).
\end{aligned}
\label{eq:impurity-total-main}
\end{equation}
The right end is free and contributes $F_{\mathrm{open}}$. The left end contains the impurity and contributes $F_B^\theta=F_{\mathrm{open}}+F_\theta$. The corresponding entropies are $S_B^\theta=-\partial_TF_B^\theta$, $S_{\mathrm{open}}=-\partial_TF_{\mathrm{open}}$, and $S_\theta=-\partial_TF_\theta$. Here $F_{\mathrm{open}}$ is the free energy of one end of the homogeneous open chain at zero field and is independent of $\theta$.

The contribution from a free end and the impurity contribution are given by eqs.~\eqref{main:eq:free-end-free-energy} and \eqref{main:eq:impurity-free-energy}, respectively. The auxiliary function is independent of $\theta$, so the impurity coupling enters through the shifted kernel.

The zero-temperature entropy of a free end is given by the zero-field branch of Eq.~\eqref{boundary:eq:zero-temperature-boundary-entropy}. At low temperatures, we find
\begin{equation}
S_{\mathrm{open}}(T)-S_{\mathrm{open}}(0)\simeq\begin{cases}
\tilde aT+\tilde bT^{\tilde q},&\Delta=0.3,\ 0.7,\\
T[\tilde a+\tilde b\ln(1/T)],&\Delta=0.5.
\end{cases}
\label{impurity:eq:open-fit}
\end{equation}
The fits in Eq.~\eqref{impurity:eq:open-fit} give a leading linear correction at $\Delta=0.3$, a logarithmically enhanced linear correction at $\Delta=0.5$, and a leading $T^{\tilde q}$ correction with $\tilde q\simeq0.678$ at $\Delta=0.7$. Table~\ref{impurity:tab:open-fit} lists the parameters obtained over $10^{-7}\le T\le10^{-4}$. With the fit parameters held fixed, we compare the fitted entropy with numerical results down to $T=10^{-8}$. Details of this comparison are given in appendix~\ref{impurity:supp:open-fit}. The low-temperature forms in Eq.~\eqref{impurity:eq:open-fit} agree with field-theory predictions for a free end of the XXZ chain~\cite{SirkerBortz2006}.

\begin{table}[!t]
\centering
\normalsize
\setlength{\tabcolsep}{6pt}
\renewcommand{\arraystretch}{1.15}
\begin{tabular}{crrr}
\hline
$\Delta$ & \multicolumn{1}{c}{$\tilde a$} & \multicolumn{1}{c}{$\tilde b$} & \multicolumn{1}{c}{$\tilde q$}\\\hline
0.3 & 0.18345728 & -0.05773840 & 1.3498378\\
0.5 & 0.12833099 & 0.03207388 & ---\\
0.7 & -0.00226784 & 0.13973287 & 0.6779996\\
\hline
\end{tabular}
\caption{Coefficients and exponents of the fits to the entropy of a single free end at zero field in Eq.~\eqref{impurity:eq:open-fit}, determined over $10^{-7}\le T\le10^{-4}$. The zero-temperature entropy is fixed by the zero-field branch of Eq.~\eqref{boundary:eq:zero-temperature-boundary-entropy}. A dash indicates that the exponent $\tilde q$ is not used.}
\label{impurity:tab:open-fit}
\end{table}

\begin{figure*}[!t]
\centering
\includegraphics[width=\textwidth]{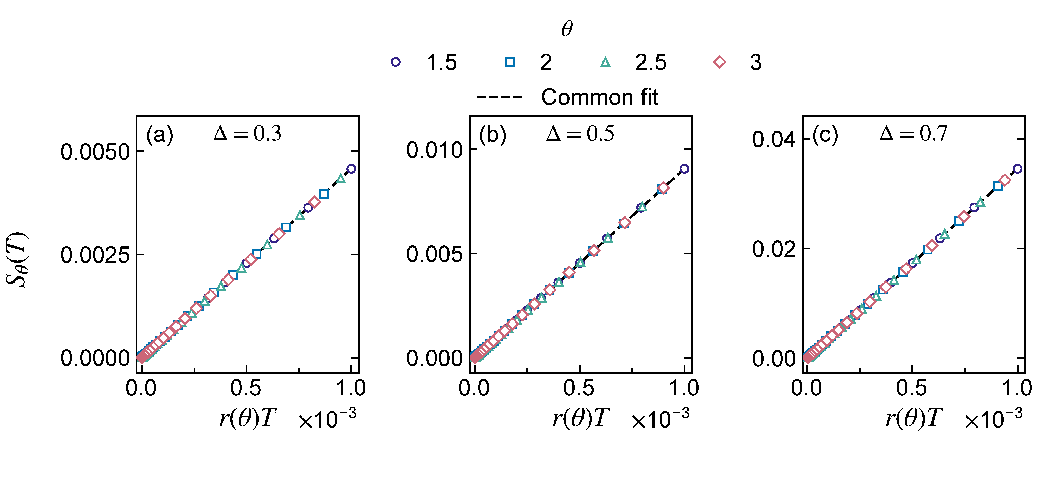}
\caption{Scaling collapse of the impurity entropy at zero boundary magnetic fields for (a) $\Delta=0.3$, (b) $\Delta=0.5$, and (c) $\Delta=0.7$. Open symbols show results from the Fourier formulation for $\theta=1.5,2,2.5,3$, with the numerically evaluated free-end contribution subtracted: $S_\theta=S_B^\theta-S_{\mathrm{open}}$. The curves nearly collapse by rescaling the temperature alone, $x=r(\theta)T$, where $r(\theta)=\cosh(c\theta)/\cosh(1.5c)$ and $c$ is fitted. Black dashed curves show the common fits $S_\theta\simeq a_{\mathrm{imp}}x+b_{\mathrm{imp}}x^3$ at each anisotropy. Both axes are linear; the common range $x\le10^{-3}$ corresponds to different temperature intervals for different $\theta$.}
\label{impurity:fig:impurity_af_scaling}
\end{figure*}

The Fourier results for $S_B^\theta$ are compared with direct contour calculations in appendix~\ref{guide:e1}, with excellent agreement over $10^{-4}\le T\le0.5$. We calculate the impurity entropy as $S_\theta=S_B^\theta-S_{\mathrm{open}}$, with both terms evaluated numerically. At fixed anisotropy, the impurity entropy curves for $\theta=1.5,2,2.5,3$ nearly collapse onto a single curve when plotted against $r(\theta)T$, where $r(\theta)=\cosh(c\theta)/\cosh(1.5c)$ (figure~\ref{impurity:fig:impurity_af_scaling}). At each anisotropy, the rescaled impurity entropy curves are well described by a common form $a_{\mathrm{imp}}x+b_{\mathrm{imp}}x^3$, where $x=r(\theta)T$. In terms of temperature $T$, this gives
\begin{equation}
S_\theta(T;\theta)\simeq \tilde A\,T\cosh(c\theta)+\tilde B\,T^3\cosh^3(c\theta).
\label{impurity:eq:impurity-fit}
\end{equation}
Appendix~\ref{guide:e3} presents the boundary and impurity entropies as functions of temperature before rescaling.

For $\theta=1.5,2,2.5,$ and $3$, we first fit $\tilde A$ and $c$ over $10^{-8}\le T\le10^{-7}$. With $\tilde A$ and $c$ fixed, we then fit $\tilde B$ over the common rescaled-temperature window $r(\theta)T\le10^{-3}$. Table~\ref{impurity:tab:impurity-fit} lists the resulting parameters. For $\Delta=0.3$ and $0.5$, the maximal absolute deviations of Eq.~\eqref{impurity:eq:impurity-fit} from the FFT results are $2.85\times10^{-10}$ and $6.69\times10^{-10}$ over $10^{-8}\le T\le1.995\times10^{-5}$ and $10^{-8}\le T\le10^{-5}$, respectively. For $\Delta=0.7$, the maximal absolute deviation is $1.55\times10^{-9}$ over $10^{-8}\le T\le10^{-7}$. These comparisons include all four values of $\theta$.

\begin{table}[!t]
\centering
\normalsize
\setlength{\tabcolsep}{6pt}
\renewcommand{\arraystretch}{1.15}
\begin{tabular}{crrr}
\hline
$\Delta$ & \multicolumn{1}{c}{$\tilde A$} & \multicolumn{1}{c}{$\tilde B$} & \multicolumn{1}{c}{$c$}\\\hline
0.3 & 0.2212062 & -0.04736422 & 2.481308\\
0.5 & 0.2015333 & -0.03623708 & 3.000000\\
0.7 & 0.1856306 & -0.02809363 & 3.949706\\
\hline
\end{tabular}
\caption{Parameters of the impurity entropy fit in Eq.~\eqref{impurity:eq:impurity-fit} for $\theta=1.5,2,2.5,3$. The parameters $\tilde A$ and $c$ are determined over $10^{-8}\le T\le10^{-7}$; with these fixed, $\tilde B$ is fitted over $r(\theta)T\le10^{-3}$.}
\label{impurity:tab:impurity-fit}
\end{table}

With the same Hamiltonian normalization, both the prefactor $\tilde A$ and the parameter $c$ governing the coupling dependence of the linear term agree with the corresponding values for a single integrable impurity in the periodic XXZ chain~\cite{Yahagi2015Crossover}.

Combining Eqs.~\eqref{eq:impurity-total-main} and \eqref{impurity:eq:impurity-fit}, we obtain the low-temperature boundary entropy,
\begin{equation}
S_B^\theta(T)\simeq S_{\mathrm{open}}(T)+\tilde A\,T\cosh(c\theta)+\tilde B\,T^3\cosh^3(c\theta).
\label{impurity:eq:total-fit}
\end{equation}


\section{Conclusion}
We have constructed an integrable open spin-1/2 XXZ chain with boundary magnetic fields and an end impurity. Using the quantum transfer matrix, we derive its exact finite-temperature free energy. In the thermodynamic limit, the boundary free energy is exactly the sum of the contributions from the free ends, boundary magnetic fields, and impurity. In the homogeneous limit, the low-temperature boundary entropy curves for different weak transverse end fields nearly collapse onto a single curve after rescaling temperature alone. The extracted temperature scale follows an approximate power law in the field strength. The numerical results suggest a leading linear correction for $\Delta<1/2$, a logarithmically enhanced linear correction at $\Delta=1/2$, and a leading noninteger power for $\Delta>1/2$.

Furthermore, the entropy of a free end exhibits leading low-temperature corrections that are linear, logarithmically enhanced linear, and fractional-power at $\Delta=0.3$, $0.5$, and $0.7$, respectively. At zero boundary magnetic fields, the boundary entropy separates exactly into a coupling-independent contribution from a free end and an impurity term. At fixed anisotropy, the low-temperature impurity entropy curves for different couplings nearly collapse onto a single curve after rescaling temperature alone. The linear-in-temperature term of the impurity entropy agrees with the corresponding result for a single impurity in the periodic XXZ chain. The field-dependent scaling and the exact entropy decomposition provide lattice benchmarks for field-theoretical and numerical studies of boundary thermodynamics.

\FloatBarrier

\acknowledgments
We thank Professor Yupeng Wang for his valuable discussions and continuous encouragements. The financial supports from National Program for Basic Research of MOST (Grant No. 2021YFA1402104) and National Natural Science Foundation of China (Grant Nos. 12675004, 12675006, 12647102, 12547107 and 12434006) are gratefully acknowledged.

\setcounter{secnumdepth}{2}
\clearpage

\raggedbottom
\setlength{\textfloatsep}{12pt plus 2pt minus 2pt}
\setlength{\floatsep}{10pt plus 2pt minus 2pt}
\setlength{\intextsep}{8pt plus 2pt minus 2pt}
\renewcommand{\topfraction}{0.90}
\renewcommand{\bottomfraction}{0.85}
\renewcommand{\textfraction}{0.05}
\renewcommand{\floatpagefraction}{0.90}
\setcounter{topnumber}{5}
\setcounter{totalnumber}{6}
\makeatletter
\setlength{\@fptop}{0pt}
\setlength{\@fpsep}{12pt plus 2pt}
\setlength{\@fpbot}{0pt plus 1fil}
\makeatother

\setcounter{section}{0}
\appendix
\setcounter{subsection}{0}
\setcounter{equation}{0}

\counterwithin{equation}{section}
\renewcommand{\theequation}{\thesection.\arabic{equation}}
\renewcommand{\theHequation}{supp.\arabic{equation}}
\renewcommand{\theHfigure}{supp.\arabic{figure}}
\renewcommand{\theHtable}{supp.\arabic{table}}
\renewcommand{\theHsection}{supp.\arabic{section}}

\renewcommand{\thefigure}{\arabic{figure}}

\renewcommand{\thetable}{\arabic{table}}

\FloatBarrier
\section{QTM eigenvalues and auxiliary function}
\label{supp:contents:2}
The QTM monodromy matrix is written as
\begin{equation}
T_{\mathrm{QTM},0}(u)=\begin{pmatrix}A(u)&B(u)\\C(u)&D(u)\end{pmatrix},
\qquad t_{\mathrm{QTM}}(u)=A(u)+D(u).
\label{eq:aba-monodromy}
\end{equation}
The corresponding eigenvalue is
\begin{equation}
\Lambda(u)=\lambda_+(u)\frac{Q(u-i\gamma)}{Q(u)}
+\lambda_-(u)\frac{Q(u+i\gamma)}{Q(u)},
\label{eq:aba-eigenvalue}
\end{equation}
where
\begin{equation}
\begin{aligned}
\lambda_+(u)&=[\sinh(u+\omega)\sinh(u-\omega+i\gamma)]^N,\qquad
\lambda_-(u)=[\sinh(u-\omega)\sinh(u+\omega-i\gamma)]^N,\\
Q(u)&=\prod_{j=1}^{n}\sinh(u-\lambda_j).
\end{aligned}
\label{eq:aba-bare-functions}
\end{equation}
We define the auxiliary function
\begin{equation}
\mathfrak a_N(u)=\frac{\lambda_-(u)}{\lambda_+(u)}
\frac{Q(u+i\gamma)}{Q(u-i\gamma)},
\label{eq:auxiliary-function}
\end{equation}
The Bethe equations are obtained by demanding the cancellation of the poles in eq.~\eqref{eq:aba-eigenvalue} at the zeros of $Q(u)$:
\begin{equation}
1+\mathfrak a_N(\lambda_j)=0,\qquad j=1,\ldots,n.
\label{eq:bethe-equations}
\end{equation}
The dominant QTM eigenstate contains $n=N$ roots arranged in pairs,
\begin{equation}
\{\lambda_j\}_{j=1}^{N}=\{\lambda_1^+,-\lambda_1^+,\ldots,\lambda_{N/2}^+,-\lambda_{N/2}^+\}.
\label{eq:paired-roots}
\end{equation}
The corresponding right and left eigenvectors are constructed as
\begin{equation}
|\Psi_0\rangle\propto\prod_{j=1}^{N}B(\lambda_j)|0\rangle,
\qquad
\langle\widetilde\Psi_0|\propto\langle0|\prod_{j=1}^{N}C(\lambda_j),
\label{eq:aba-vectors}
\end{equation}
where $|0\rangle=|\uparrow\rangle^{\otimes2N}$ is the fully polarized reference state.

\FloatBarrier
\section{Boundary overlaps}
\label{supp:contents:3}
The boundary contribution involves the normalized product of overlaps
\begin{equation}
\frac{\langle\Psi_+(\omega)|\Psi_0\rangle
\langle\widetilde\Psi_0|\Psi_-(\omega)\rangle}
{\langle\widetilde\Psi_0|\Psi_0\rangle}.
\label{eq:normalized-overlap}
\end{equation}

For the paired on-shell roots in Eq.~\eqref{eq:paired-roots}, we use the following extension of the overlap formula of Pozsgay and R\'akos~\cite{PozsgayRakos2018} to unequal boundary magnetic fields:
\begin{equation}
\frac{\langle\Psi_+(\omega)|\Psi_0\rangle
\langle\widetilde\Psi_0|\Psi_-(\omega)\rangle}
{\langle\widetilde\Psi_0|\Psi_0\rangle}=[\sinh(2i\gamma-2\omega)\sinh(2\omega)]^N
\prod_{j=1}^{N/2}u(\lambda_j^+)
\frac{\det G^+}{\det G^-},
\label{eq:overlap-determinant}
\end{equation}
where the one-particle overlap function is
\begin{equation}
u(\lambda)=\frac{
\displaystyle\prod_{s=L,R}\sinh(\lambda+\alpha_s)\sinh(\lambda-\alpha_s)
\cosh(\lambda+\beta_s)\cosh(\lambda-\beta_s)
}{\sinh(\lambda+i\gamma/2)\sinh(\lambda-i\gamma/2)
\cosh(\lambda+i\gamma/2)\cosh(\lambda-i\gamma/2)\sinh^2\lambda\cosh^2\lambda}.
\label{eq:one-particle-overlap}
\end{equation}
The $N/2\times N/2$ Gaudin-like matrices are
\begin{equation}
G^\pm_{jk}=\delta_{jk}m_j-\left[
\varphi(\lambda_j^+-\lambda_k^+)
\pm\varphi(\lambda_j^++\lambda_k^+)\right],
\label{eq:gaudin-paired}
\end{equation}
with
\begin{equation}
m_j=\left.\frac{\mathfrak a_N'(u)}{\mathfrak a_N(u)}\right|_{u=\lambda_j^+},
\qquad
\varphi(u)=-\frac{i\sin2\gamma}{\sinh(u+i\gamma)\sinh(u-i\gamma)}.
\label{eq:gaudin-kernel}
\end{equation}
In Eq.~\eqref{eq:gaudin-kernel}, the derivative is taken with respect to $u$ at fixed Bethe roots before setting $u=\lambda_j^+$.
The full Gaudin matrix, $G_{jk}=\delta_{jk}\mathfrak a_N'(\lambda_j)/\mathfrak a_N(\lambda_j)-\varphi(\lambda_j-\lambda_k)$,
factorizes into its even and odd sectors,
\begin{equation}
\det G=\det G^+\det G^-.
\label{eq:gaudin-factorization}
\end{equation}
For paired Bethe roots, symmetric and antisymmetric combinations under $\lambda\to-\lambda$ block-diagonalize the Gaudin
matrix into $G^+$ and $G^-$, respectively, yielding the factorization in Eq.~\eqref{eq:gaudin-factorization}.

Following Ref.~\cite{PozsgayRakos2018}, we obtain the Trotter limit of the determinant ratio,
\begin{equation}
\lim_{N\to\infty}\frac{\det G^+}{\det G^-}
=\frac{\det(1-\widehat H^+)}{\det(1-\widehat H^-)}.
\label{eq:fredholm-limit}
\end{equation}
Here $\mathfrak a(u)=\lim_{N\to\infty}\mathfrak a_N(u)$ at fixed temperature, with $\mathfrak a_N(u)$ defined in Eq.~\eqref{eq:auxiliary-function}.
The Fredholm operators are
\begin{equation}
(\widehat H^\pm g)(x)=\oint_{\mathcal C}\frac{dv}{2\pi i}
\frac{\mathfrak a(v)}{1+\mathfrak a(v)}
\frac{\varphi(x-v)\pm\varphi(x+v)}{2}\,g(v).
\label{eq:fredholm-operators}
\end{equation}
The contour $\mathcal C$ is specified in Sec.~\ref{supp:contents:4}.

\FloatBarrier
\section{Auxiliary function, dominant eigenvalue, and analytic domains}
\label{supp:contents:4}
\subsection{Auxiliary function and nonlinear integral equation}
To eliminate the explicit dependence on the Bethe roots, we introduce a counterclockwise contour $\mathcal C$ enclosing the
roots of the dominant state and the $N$th-order pole at $u=-\omega$. The contour lies within the physical strip
$|\operatorname{Im}u|<\gamma/2$ and encloses no additional zeros or poles of $1+\mathfrak a_N(u)$.
For a function $f$ analytic and nonzero inside and on $\mathcal C$,
\begin{equation}
\sum_{j=1}^{N}\ln f(\lambda_j)=N\ln f(-\omega)
-\oint_{\mathcal C}\frac{dv}{2\pi i}\frac{f'(v)}{f(v)}\ln[1+\mathfrak a_N(v)],
\label{eq:root-sum-contour}
\end{equation}
with consistent choices of logarithm branches. Applying this identity to Eq.~\eqref{eq:auxiliary-function} gives
\begin{equation}
\ln\mathfrak a_N(u)={}N\ln
\frac{\sinh(u+i\gamma+\omega)\sinh(u-\omega)}
{\sinh(u+i\gamma-\omega)\sinh(u+\omega)}
+\oint_{\mathcal C}\frac{dv}{2\pi i}\,\varphi(u-v)\ln[1+\mathfrak a_N(v)].
\label{eq:finite-nlie}
\end{equation}
This representation requires $u\pm i\gamma+i\pi m$ to lie outside and off $\mathcal C$ for every $m\in\mathbb Z$.
For a horizontal contour bounded by $\operatorname{Im}v=\pm c$, with $0<c<\gamma/2$, the condition is
\begin{equation}
|\operatorname{Im}u+\gamma+\pi m|>c,\qquad
|\operatorname{Im}u-\gamma+\pi m|>c,\qquad m\in\mathbb Z.
\label{eq:nlie-domain}
\end{equation}
For a finite closed contour, the geometric exclusion condition stated above applies. Taking the Trotter limit, we obtain
\begin{equation}
\ln\mathfrak a(u)=\frac{2\sin^2\gamma}{T\,\sinh u\,\sinh(u+i\gamma)}
+\oint_{\mathcal C}\frac{dv}{2\pi i}\,\varphi(u-v)\ln[1+\mathfrak a(v)].
\label{eq:nlie}
\end{equation}
The conditions above exclude poles of the integration kernel. The driving term in the Trotter-limit equation is singular
at $u=i\pi m$ and $u=-i\gamma+i\pi m$, with $m\in\mathbb Z$.

\subsection{Dominant eigenvalue and impurity parameter domains}
The dominant eigenvalue can be written as
\begin{equation}
\Lambda_0(u)=[1+\mathfrak a_N(u)]
[\sinh(u+\omega)\sinh(u+i\gamma-\omega)]^N
\prod_{j=1}^{N}\frac{\sinh(\lambda_j-u+i\gamma)}{\sinh(\lambda_j-u)}.
\label{eq:eigenvalue-product}
\end{equation}
Converting the root product into a contour integral yields
\begin{equation}
\resizebox{0.96\linewidth}{!}{$\displaystyle
\begin{aligned}
\ln\Lambda_0(u)={}&N\ln[\sinh(u+i\gamma-\omega)\sinh(u-i\gamma+\omega)]\\
&+\oint_{\mathcal C}\frac{dv}{2\pi i}
[\coth(v-u)-\coth(v-u+i\gamma)]\ln[1+\mathfrak a_N(v)]
+(1-\delta_u)\ln[1+\mathfrak a_N(u)].
\end{aligned}
$}
\label{eq:eigenvalue-contour}
\end{equation}
Here, $\delta_u=1$ if a periodic image $u+i\pi m$ lies inside $\mathcal C$, and $\delta_u=0$ otherwise.
Equation~\eqref{eq:eigenvalue-contour} assumes that all points $u-i\gamma+i\pi m$ lie outside the contour;
points on the contour are excluded, and logarithm branches are fixed by continuation from Eq.~\eqref{eq:eigenvalue-product}.

For real $\theta$, we choose $\mathcal C$ to enclose both $0$ and $-\theta$.
Since $\delta_{-\theta}=1$, the last term in Eq.~\eqref{eq:eigenvalue-contour} vanishes at $u=-\theta$. Taking the Trotter limit then gives
\begin{equation}
\resizebox{0.96\linewidth}{!}{$\displaystyle
\lim_{N\to\infty}\ln\frac{\Lambda_0(-\theta)}{(\sin^2\gamma+\sinh^2\theta)^N}
\quad=-\frac{2\cos\gamma\,\sin^2\gamma}{T(\sin^2\gamma+\sinh^2\theta)}
+\oint_{\mathcal C}\frac{dv}{2\pi i}
\frac{i\sin\gamma}{\sinh(v+\theta)\sinh(v+\theta+i\gamma)}\ln[1+\mathfrak a(v)].
$}
\label{eq:impurity-eigenvalue-integral}
\end{equation}
Substituting eq.~\eqref{eq:impurity-eigenvalue-integral} into eq.~\eqref{main:eq:boundary-free-energy-qtm}, the term outside the contour integral cancels the first term in the exponential prefactor. The remaining impurity contribution is given by eq.~\eqref{main:eq:impurity-free-energy}.
At $\theta=0$, substitution into Eq.~\eqref{main:eq:bulk-free-energy} yields
\begin{equation}
f=-T\oint_{\mathcal C}\frac{dv}{2\pi i}
\frac{i\sin\gamma}{\sinh v\,\sinh(v+i\gamma)}\ln[1+\mathfrak a(v)].
\label{eq:bulk-free-energy-integral}
\end{equation}

For real $\theta$, horizontal branches at $\operatorname{Im}v=\pm c$, with $0<c<\gamma/2$, enclose $-\theta$ and exclude its shifted poles.
For $\theta=i\vartheta$, $0<\vartheta<\pi/2$, $\vartheta\ne\gamma$, a sufficient contour choice is
\begin{equation}
0<c<\min\!\left\{\frac\gamma2,\frac\pi2-\gamma,\vartheta,|\vartheta-\gamma|\right\}.
\label{eq:impurity-contour-main}
\end{equation}
With this choice of $c$, the point $-i\vartheta$ lies outside $\mathcal C$, so the term
$-T\ln[1+\mathfrak a(-i\vartheta)]$ is retained in $F_{i\vartheta}$. The same contour
also satisfies the shifted-pole exclusion conditions of the nonlinear integral equation at $u=-i\vartheta$, allowing $\mathfrak a(-i\vartheta)$ to
be evaluated on that contour.
\FloatBarrier
\section{Numerical results with boundary magnetic fields}
\label{supp:contents:7}
\label{supp:sec:numerical-validation}
\subsection{Exact-diagonalization benchmark for unequal transverse boundary magnetic fields}
\label{supp:sec:ed-unequal-boundary-validation}
We compare the total boundary free energy $F_B^{\mathrm{tot}}=F_{B,L}+F_{B,R}+F_\theta$ in Eq.~\eqref{main:eq:free-energy-split} with exact diagonalization (ED), using unequal transverse fields and zero longitudinal fields at $\Delta=0.5$. The QTM result is evaluated by direct iteration of Eq.~\eqref{eq:nlie} and substitution into Eqs.~\eqref{main:eq:free-end-free-energy}--\eqref{main:eq:impurity-free-energy}, including the Fredholm determinant ratio. For ED, the finite-chain free energy is calculated from the complete spectrum of the Hamiltonian in Eq.~\eqref{main:eq:hamiltonian} as $F_L=-T\ln\sum_n e^{-E_n/T}$. Table~\ref{tab:ed-unequal-boundary-benchmark} compares the two results.

\begin{table}[!t]
\centering
\normalsize
\setlength{\tabcolsep}{6pt}
\renewcommand{\arraystretch}{1.15}
\begin{tabular}{ccccrrr}
\hline
$T$ & $h_{x,L}$ & $h_{x,R}$ & $\theta$ & ED & QTM & ED$-$QTM\\
\hline
1 & 0.2 & 0.4 & 0 & -1.00102734 & -0.99811412 & $-2.91\times10^{-3}$\\
1 & 0.2 & 0.4 & 0.4 & -0.69141666 & -0.69093829 & $-4.78\times10^{-4}$\\
1 & 0.3 & 0.5 & 0 & -1.04815329 & -1.04644364 & $-1.71\times10^{-3}$\\
1 & 0.3 & 0.5 & 0.8 & -0.23425236 & -0.23488943 & $6.37\times10^{-4}$\\
2 & 0.2 & 0.4 & 0 & -1.49390782 & -1.49390744 & $-3.81\times10^{-7}$\\
2 & 0.2 & 0.4 & 0.4 & -1.26189147 & -1.26189204 & $5.64\times10^{-7}$\\
2 & 0.3 & 0.5 & 0 & -1.52481308 & -1.52481260 & $-4.85\times10^{-7}$\\
2 & 0.3 & 0.5 & 0.8 & -0.91606136 & -0.91606399 & $2.63\times10^{-6}$\\
\hline
\end{tabular}
\caption{Comparison of the total boundary free energy $F_B^{\mathrm{tot}}$ from exact diagonalization (ED) and the quantum transfer matrix (QTM), for unequal transverse end fields at $\Delta=0.5$ and $h_{z,L}=h_{z,R}=0$. ED values are extrapolated from chains of even lengths $L=6,8,10,12,14$, independently of the QTM results. The last column lists the signed difference ED$-$QTM.}
\label{tab:ed-unequal-boundary-benchmark}
\end{table}

We extrapolate the ED free energies using
\begin{equation}
F_L=(L-1)f_{\mathrm{ED}}+C_{\mathrm{ED}}+Ae^{-k(L-6)},\qquad k>0,
\label{eq:ed-unequal-boundary-extrapolation}
\end{equation}
where $C_{\mathrm{ED}}$ estimates $F_B^{\mathrm{tot}}$. For each trial $k$, we fit $f_{\mathrm{ED}}$, $C_{\mathrm{ED}}$, and $A$ by linear least squares and select the $k$ that minimizes the residual over $0.005\le k\le4$. All parameters are determined from ED alone, without a QTM constraint. At $\theta=0$, $F_\theta=f$, so $F_B^{\mathrm{tot}}=F_{B,L}+F_{B,R}+f$.

The independently extrapolated ED results agree with the QTM boundary free energies, with absolute differences of $3.8\times10^{-7}$--$2.6\times10^{-6}$ at $T=2$ and $4.8\times10^{-4}$--$2.9\times10^{-3}$ at $T=1$. The uncertainty of the finite-size extrapolation is estimated by excluding the shortest chain from the fit. These shifts are comparable in magnitude to the differences between the ED and QTM results. The comparison tests the boundary free-energy contributions in eqs.~\eqref{main:eq:free-end-free-energy}--\eqref{main:eq:impurity-free-energy} for both the homogeneous and impurity chains with unequal end fields.

\subsection{Fourier and contour calculations for the homogeneous chain}
\label{guide:d2}
\begin{figure}[!t]
\centering
\includegraphics[width=0.95\textwidth]{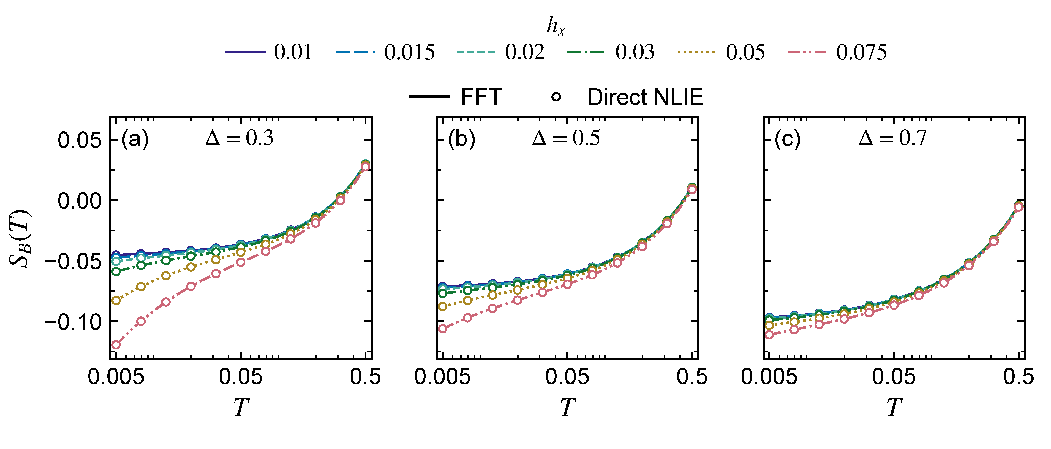}
\caption{Numerical verification of the boundary entropy for (a) $\Delta=0.3$, (b) $\Delta=0.5$, and (c) $\Delta=0.7$. Lines show results from the Fourier formulation, and open circles show direct iteration of the contour equation, for the six transverse fields indicated, with $h_y=h_z=0$. The two evaluations overlap on the plotted scale throughout $0.005\le T\le0.5$. Each circle represents a directly computed value without interpolation. The temperature axis is logarithmic, and the entropy axis is linear.}
\label{boundary:fig:fft-direct-entropy}
\end{figure}

The boundary entropies obtained from the Fourier formulation are in excellent agreement with those from direct contour calculations over $0.005\le T\le0.5$ for all six transverse fields and three anisotropies (figure~\ref{boundary:fig:fft-direct-entropy}). At shared temperature points, the maximum absolute differences are $2.5\times10^{-14}$, $1.1\times10^{-12}$, and $3.8\times10^{-10}$ for $\Delta=0.3,0.5,0.7$, respectively.

\par

\par

\label{supp:contents:8}
\label{sec:additional-homogeneous-results}

\subsection{Boundary entropy across anisotropies}
\label{guide:d3}
\begin{figure}[!t]
\centering
\includegraphics[width=0.95\textwidth]{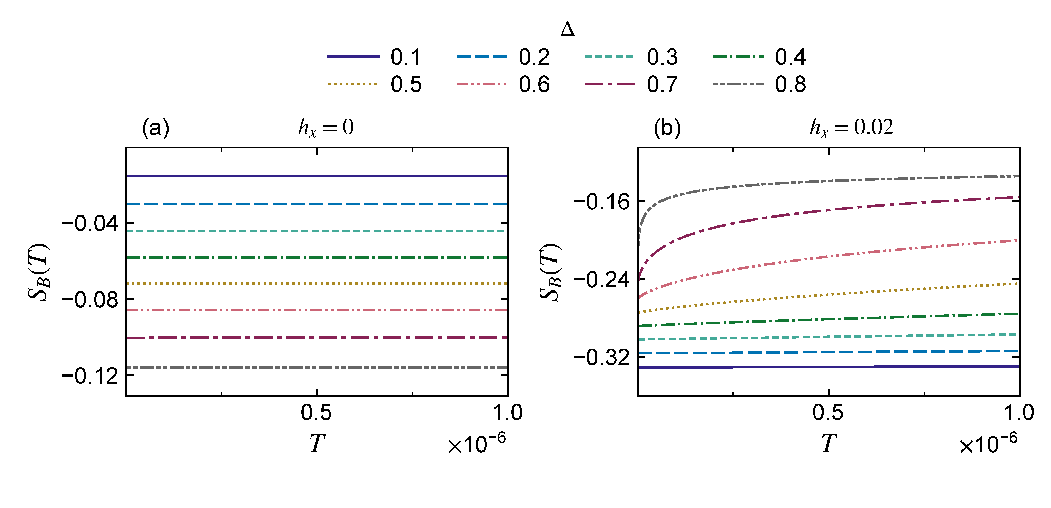}
\caption{Effect of a transverse end field on the low-temperature boundary entropy for (a) $h_x=0$ and (b) $h_x=0.02$, with $h_y=h_z=0$. Colors and line styles identify the same anisotropies, $\Delta=0.1,0.2,\ldots,0.8$, in both panels. Lines connect 61 Fourier evaluations per curve over $10^{-12}\le T\le10^{-6}$. The zero-field curves are nearly temperature independent on the plotted scale, whereas a finite field produces increasingly pronounced thermal variation at larger anisotropies. Both axes are linear; vertical ranges differ between panels.}
\label{boundary:fig:delta-scan-zero-finite-field}
\end{figure}

A transverse end field produces a pronounced anisotropy dependence in the thermal correction to the boundary entropy (figure~\ref{boundary:fig:delta-scan-zero-finite-field}). At zero field, the entropy remains nearly temperature independent on the displayed scale for all eight anisotropies. At $h_x=0.02$, the thermal variation becomes increasingly visible as $\Delta$ increases, evolving from nearly linear behavior at smaller anisotropies to pronounced curvature at larger anisotropies.
\par

\par

\subsection{Temperature rescaling and fitting procedure}
\label{guide:d4}
\par

\par

\begin{figure}[!t]
\centering
\includegraphics[width=0.95\textwidth]{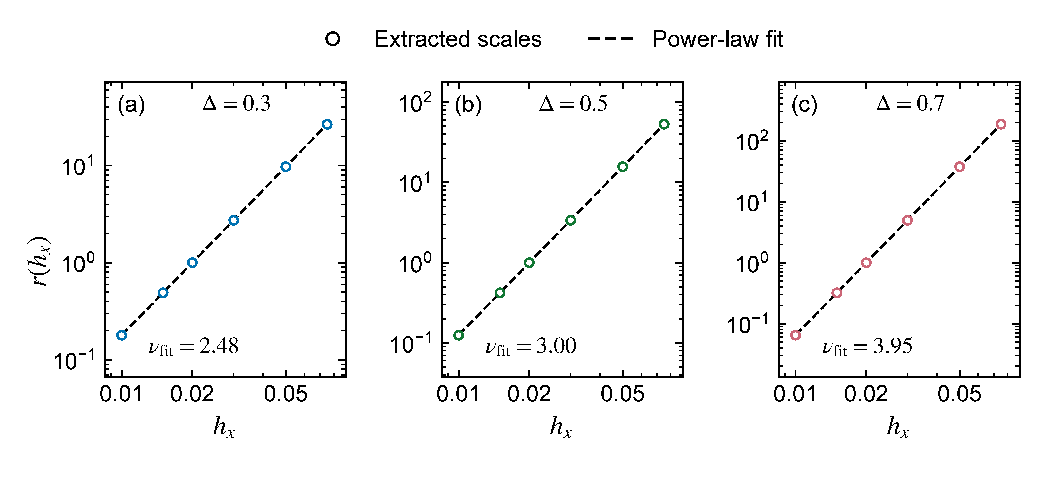}
\caption{Power-law field dependence of the relative temperature scale for (a) $\Delta=0.3$, (b) $\Delta=0.5$, and (c) $\Delta=0.7$, with $h_y=h_z=0$. Open circles show $r(h_x)$ extracted separately from the boundary-entropy collapse at each field and normalized by $r(0.02)=1$. Black dashed lines show fits to Eq.~\eqref{boundary:eq:field-scale-power-law} over $0.01\le h_x\le0.075$; the fitted exponents are indicated in each panel. Both axes are logarithmic.}
\label{boundary:fig:field-scale-power-law}
\end{figure}

The temperature scales extracted from the entropy collapse exhibit a power-law dependence on the transverse field (figure~\ref{boundary:fig:field-scale-power-law}). For each anisotropy, the six independently extracted scales are well described over $0.01\le h_x\le0.075$ by
\begin{equation}
r(h_x)\simeq\left(\frac{h_x}{h_0}\right)^\nu,
\qquad h_0=0.02,\quad r(h_0)=1.
\label{boundary:eq:field-scale-power-law}
\end{equation}
The fitted exponent $\nu$ increases from $2.48$ to $3.00$ and $3.95$ as the anisotropy $\Delta$ increases from $0.3$ to $0.5$ and $0.7$, respectively. The fitted exponents are consistent with $\nu=\pi/\gamma$, where $\gamma=\arccos\Delta$. Comparing the fitted values with this relation, we find relative deviations of less than $0.19\%$ for all anisotropies studied, including those in appendix~\ref{boundary:sec:additional-anisotropies}.

\label{boundary:sec:fit-procedure}
\begingroup\sloppy
The entropy coefficients were obtained from a simultaneous fit to $h_x=0.01,0.015,0.02,0.03$ over $10^{-12}\leq T/r\leq10^{-8}$ at $\Delta=0.3$, $10^{-12}\leq T/r\leq10^{-10}$ at $\Delta=0.5$, and $10^{-13}\leq T/r\leq2\times10^{-11}$ at $\Delta=0.7$. The exponent $\nu$ uses all six fields over $0.01\leq h_x\leq0.075$. The entropy fits are performed over the temperature intervals specified above.
\par\endgroup

The relative temperature scales are normalized by $r(0.02)=1$. Substituting $r(h_x)\simeq(h_x/0.02)^\nu$ into the entropy fits gives the expressions in the main text, with the constant factors absorbed into $A,B,C$. For the logarithmic expression, the constant generated by this substitution is included in the linear coefficient. The fits describe the data over the temperature intervals specified above.

\subsection{Comparison with the fitted entropy}
\label{guide:d5}
\par

\par

\begin{figure}[!t]
\centering
\includegraphics[width=0.95\textwidth]{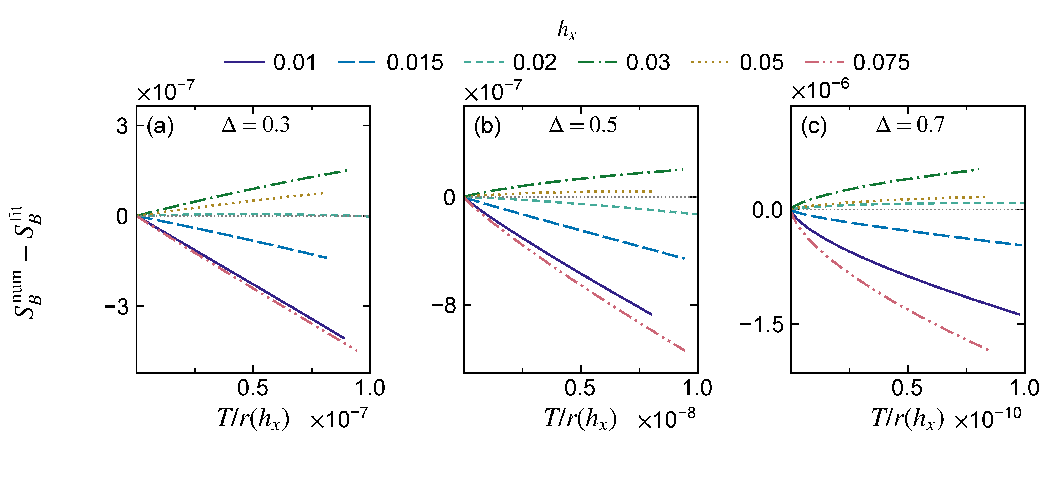}
\caption{Residuals of the combined temperature--field fits for (a) $\Delta=0.3$, (b) $\Delta=0.5$, and (c) $\Delta=0.7$. Curves show $S_B^{\mathrm{num}}-S_B^{\mathrm{fit}}$ for the six transverse fields indicated, with $h_y=h_z=0$. The fitted entropy is evaluated from Eq.~\eqref{boundary:eq:explicit-lowT-fits} using the parameters in Table~\ref{boundary:tab:explicit-lowT-coefficients}, without additional fitting. The numerical data and temperature intervals are the same as in figure~\ref{boundary:fig:common-lowT-fits}, with horizontal coordinate $T/r(h_x)$. Gray dotted lines mark zero residual. Both axes are linear; axis multipliers differ between panels.}
\label{boundary:fig:common-fit-residuals}
\end{figure}

The fits in eq.~\eqref{boundary:eq:explicit-lowT-fits} reproduce the numerical boundary entropies with maximum absolute deviations of $4.5\times10^{-7}$, $1.2\times10^{-6}$, and $1.9\times10^{-6}$ for $\Delta=0.3,0.5,0.7$, respectively (figure~\ref{boundary:fig:common-fit-residuals}). The differences between the numerical and fitted entropies are shown in figure~\ref{boundary:fig:common-fit-residuals}. These deviations have two sources: the entropy fits and the power-law fit to $r(h_x)$.

\subsection{Effective low-temperature exponents}
\par

\par

\begin{figure}[!t]
\centering
\includegraphics[width=0.95\textwidth]{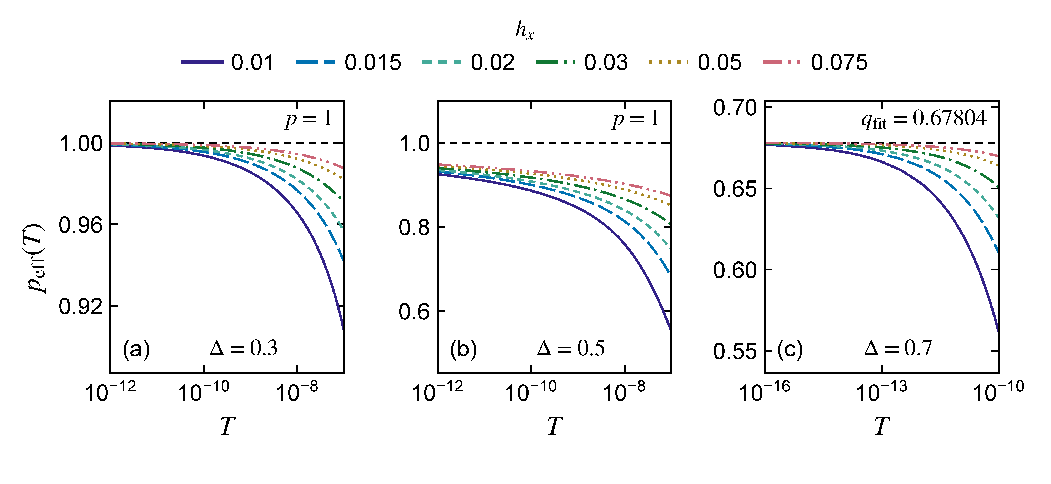}
\caption{Effective low-temperature exponent of the boundary entropy for (a) $\Delta=0.3$, (b) $\Delta=0.5$, and (c) $\Delta=0.7$, at the transverse fields indicated, with $h_y=h_z=0$. Values are calculated using Eq.~\eqref{boundary:eq:effective-entropy-exponent} from numerical entropies at $T$ and $10T$, without interpolation. Black dashed lines mark $p=1$ in (a),(b) and the fitted exponent $q=0.67804$ from Table~\ref{boundary:tab:explicit-lowT-coefficients} in (c). Upon cooling, the curves approach unity in (a), increase slowly toward unity in (b), and approach $q$ in (c). The temperature axes are logarithmic, and the exponent axes are linear.}
\label{boundary:fig:effective-exponents}
\end{figure}

To distinguish the low-temperature scaling behaviors, we evaluate the effective exponent directly from the boundary entropy:
\begin{equation}
\begin{aligned}
p_{\mathrm{eff}}(T)=\frac{1}{\ln10}
\ln\left|\frac{S_B(10T,h_x)-S_B(0)}{S_B(T,h_x)-S_B(0)}\right|.
\end{aligned}
\label{boundary:eq:effective-entropy-exponent}
\end{equation}
For a correction proportional to $T^p$, the effective exponent equals $p$. Figure~\ref{boundary:fig:effective-exponents} reveals distinct temperature dependences at the three anisotropies. At $\Delta=0.3$, $p_{\mathrm{eff}}$ approaches unity upon cooling, supporting a leading linear correction. At $\Delta=0.5$, $p_{\mathrm{eff}}$ approaches unity slowly from below upon cooling, as expected when the leading correction is linear in temperature with a logarithmic enhancement. At $\Delta=0.7$, it approaches the fractional exponent $q=0.67804$ obtained from the entropy fits. These trends provide a direct numerical check of the leading low-temperature behaviors identified in the main text.

\par

\par

\begin{figure}[!t]
\centering
\includegraphics[width=0.95\textwidth]{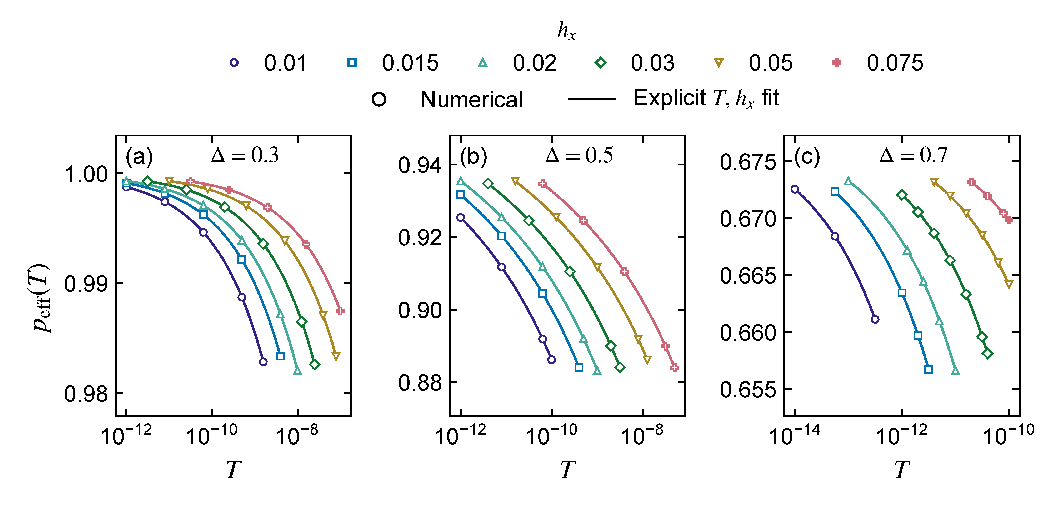}
\caption{Comparison of effective exponents from numerical and fitted boundary entropies for (a) $\Delta=0.3$, (b) $\Delta=0.5$, and (c) $\Delta=0.7$. Open symbols show results from numerical entropies, and solid lines show results from Eq.~\eqref{boundary:eq:explicit-lowT-fits}, both evaluated using the definition in Eq.~\eqref{boundary:eq:effective-entropy-exponent}. The transverse fields are indicated, with $h_y=h_z=0$. All fit parameters are fixed to the values in Table~\ref{boundary:tab:explicit-lowT-coefficients}; no additional fitting is performed. The temperature axes are logarithmic, and the exponent axes are linear.}
\label{boundary:fig:exponent-fit-comparison}
\end{figure}

The fits in eq.~\eqref{boundary:eq:explicit-lowT-fits} also reproduce the effective exponents obtained directly from the numerical entropies (figure~\ref{boundary:fig:exponent-fit-comparison}). Using the fixed parameters in Table~\ref{boundary:tab:explicit-lowT-coefficients}, the maximum absolute differences in $p_{\mathrm{eff}}$ are $2.0\times10^{-5}$, $5.3\times10^{-5}$, and $3.4\times10^{-5}$ for $\Delta=0.3,0.5,0.7$, respectively. The fitted expressions capture both the entropy corrections and the effective exponents over the temperature ranges studied, without additional fitting.

\subsection{Relative contributions of the fitted terms}
\par
\begin{figure}[!t]
\centering
\includegraphics[width=0.95\textwidth]{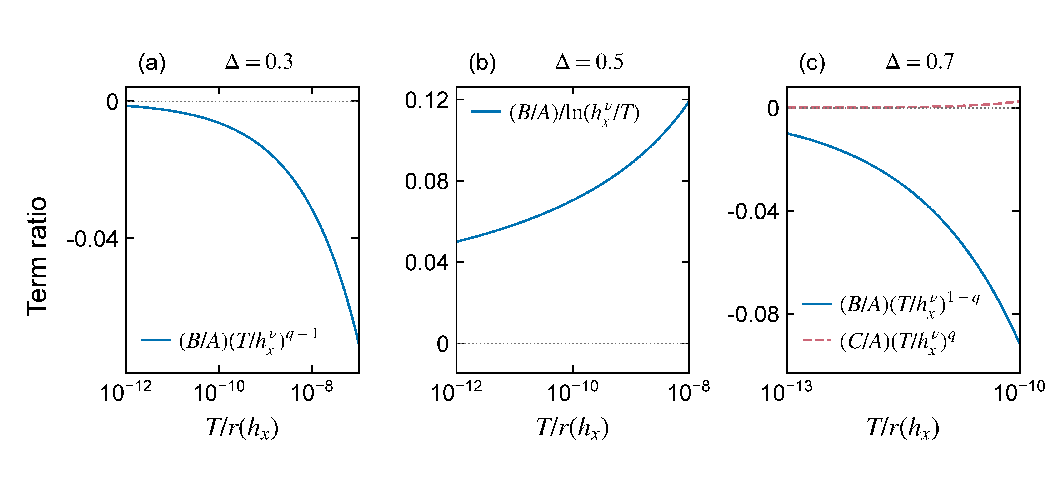}
\caption{Relative contributions of the fitted low-temperature terms for (a) $\Delta=0.3$, (b) $\Delta=0.5$, and (c) $\Delta=0.7$. Curves show the subleading-to-leading term ratios in Eq.~\eqref{boundary:eq:explicit-lowT-fits}, as specified in each panel, using the fixed coefficients in Table~\ref{boundary:tab:explicit-lowT-coefficients}. Results for $h_x=0.01,0.015,0.02,0.03,0.05,0.075$ nearly overlap when plotted against $T/r(h_x)$, where the relative scales are extracted separately for each field; $h_y=h_z=0$. Dotted lines mark zero. The horizontal axes are logarithmic, and the vertical axes are linear.}
\label{boundary:fig:term-contributions}
\end{figure}

Figure~\ref{boundary:fig:term-contributions} shows the ratios of the subleading to leading terms, calculated using the fixed coefficients in Table~\ref{boundary:tab:explicit-lowT-coefficients}. With decreasing temperature, these ratios decrease in magnitude at $\Delta=0.3$ and $0.7$, confirming the dominance of the linear and fractional-power terms, respectively. At $\Delta=0.5$, the magnitude of the ratio of the linear term to the logarithmic term vanishes as the inverse of $\ln(h_x^\nu/T)$ upon cooling, consistent with the slow approach of the effective exponent to unity.

\par

\subsection{Low-temperature scaling at additional anisotropies}
\label{boundary:sec:additional-anisotropies}

\begin{figure}[!t]
\centering
\includegraphics[width=0.95\textwidth]{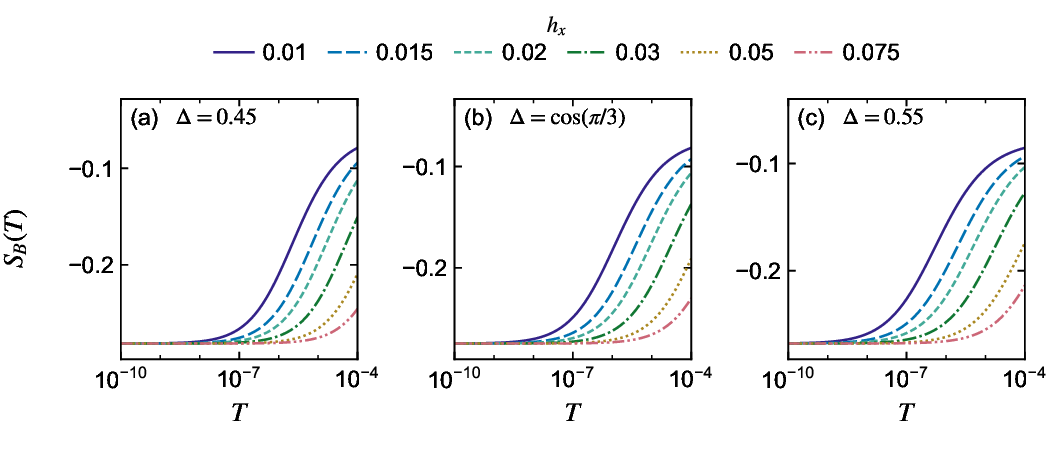}
\caption{Field dependence of the low-temperature boundary entropy. Lines show $S_B(T)$ obtained from the Fourier formulation for (a) $\Delta=0.45$, (b) $\Delta=\cos(\pi/3)$, and (c) $\Delta=0.55$, at the six transverse fields $h_x$ indicated. The field acts only at the left end, the right end is free, and $h_y=h_z=0$. All three panels cover $10^{-10}\le T\le10^{-4}$. The temperature axes are logarithmic, and the entropy axes are linear with panel-dependent ranges.}
\label{fig:additional-entropy_group_1}
\end{figure}

\begin{figure}[!t]
\centering
\includegraphics[width=0.95\textwidth]{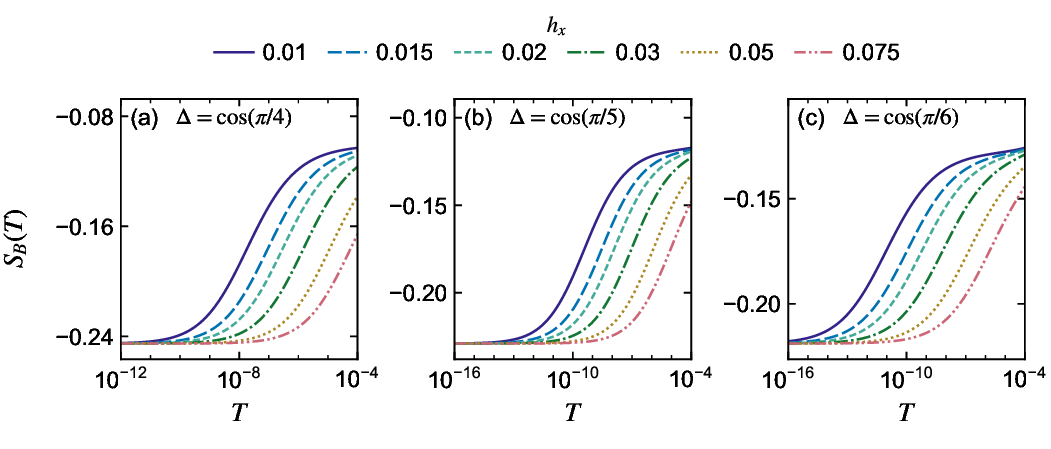}
\caption{Field dependence of the low-temperature boundary entropy. Lines show $S_B(T)$ obtained from the Fourier formulation for (a) $\Delta=\cos(\pi/4)$, (b) $\Delta=\cos(\pi/5)$, and (c) $\Delta=\cos(\pi/6)$, at the six transverse fields $h_x$ indicated. The field acts only at the left end, the right end is free, and $h_y=h_z=0$. The temperature windows are $10^{-12}\le T\le10^{-4}$ in (a) and $10^{-16}\le T\le10^{-4}$ in (b) and (c). The temperature axes are logarithmic, and the entropy axes are linear with panel-dependent ranges.}
\label{fig:additional-entropy_group_2}
\end{figure}

We extend the low-temperature analysis to six anisotropies, including $\Delta=1/2$ and values on either side. At fixed anisotropy, the boundary entropy approaches a common zero-temperature value for all nonzero transverse end fields studied. At a given temperature, weaker fields give larger thermal corrections (figures~\ref{fig:additional-entropy_group_1} and \ref{fig:additional-entropy_group_2}).

\begin{figure}[!t]
\centering
\includegraphics[width=0.95\textwidth]{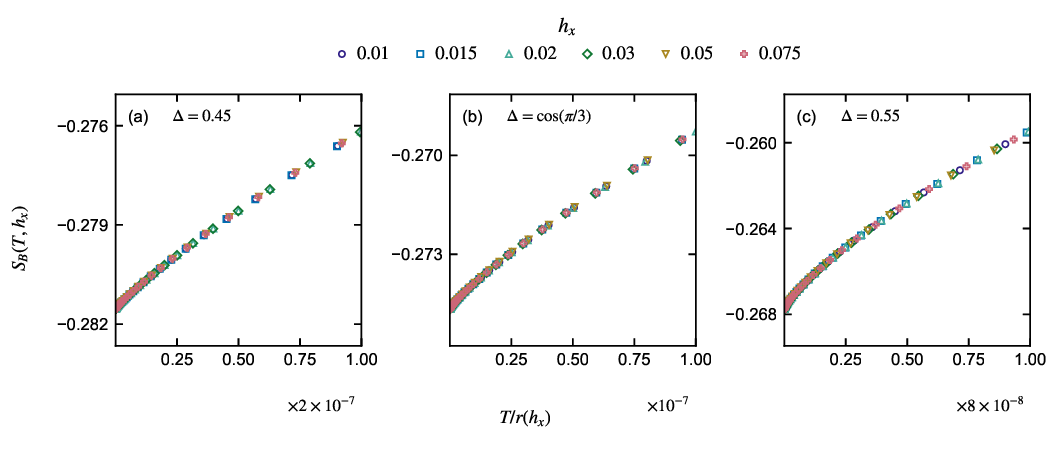}
\caption{Low-temperature single-boundary entropy $S_B(T)$ plotted against the rescaled temperature $T/r(h_x)$ for (a) $\Delta=0.45$, (b) $\Delta=\cos(\pi/3)$, and (c) $\Delta=0.55$. Open symbols show Fourier results for the six transverse fields $h_x$ indicated in the legend. The field acts at the left end, with $h_y=h_z=0$ and a free right end. The relative scales $r(h_x)$ are extracted separately for each field and normalized by $r(0.02)=1$. Both axes are linear. The ranges of $T/r(h_x)$ are $10^{-11}$ to $2\times10^{-7}$ in (a), $10^{-11}$ to $10^{-7}$ in (b), and $10^{-11}$ to $8\times10^{-8}$ in (c).}
\label{fig:additional-scaling_group_1}
\end{figure}

\begin{figure}[!t]
\centering
\includegraphics[width=0.95\textwidth]{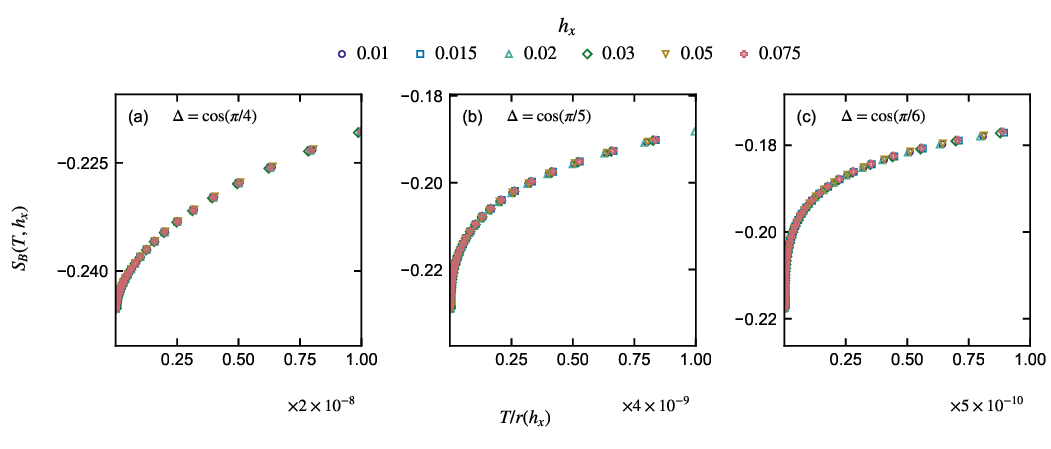}
\caption{Low-temperature single-boundary entropy $S_B(T)$ plotted against the rescaled temperature $T/r(h_x)$ for (a) $\Delta=\cos(\pi/4)$, (b) $\Delta=\cos(\pi/5)$, and (c) $\Delta=\cos(\pi/6)$. Open symbols show Fourier results for the six transverse fields $h_x$ indicated in the legend. The field acts at the left end, with $h_y=h_z=0$ and a free right end. The relative scales $r(h_x)$ are extracted separately for each field and normalized by $r(0.02)=1$. Both axes are linear. The ranges of $T/r(h_x)$ are $2\times10^{-15}$ to $2\times10^{-8}$ in (a), $4\times10^{-15}$ to $4\times10^{-9}$ in (b), and $8\times10^{-15}$ to $5\times10^{-10}$ in (c).}
\label{fig:additional-scaling_group_2}
\end{figure}

\FloatBarrier
We extract the relative temperature scale $r(h_x)$ by matching temperatures at equal boundary entropy to those at the reference field $h_x=0.02$. At each anisotropy, the curves for all six fields nearly collapse when plotted against $T/r(h_x)$ (figures~\ref{fig:additional-scaling_group_1} and \ref{fig:additional-scaling_group_2}). Over $0.01\le h_x\le0.075$, the extracted scales are well described by $r(h_x)\simeq(h_x/0.02)^\nu$. In panel order across figures~\ref{fig:additional-scaling_group_1} and \ref{fig:additional-scaling_group_2}, the fitted exponents are $\nu\simeq2.85,\,3.00,\,3.18,\,4.00,\,5.01,$ and $6.01$.

We fix $S_B(0,h_x)$ to the nonzero-field value in Eq.~\eqref{boundary:eq:zero-temperature-boundary-entropy} of the main text. We fit the entropy coefficients using data at $h_x=0.01,\,0.015,\,0.02,$ and $0.03$. With these coefficients fixed, we test the resulting expressions against the entropy data at $h_x=0.05$ and $0.075$. Substituting the power-law temperature scale and absorbing the reference-field factors into $A$, $B$, and $C$, we obtain the following fits for the six anisotropies listed in Table~\ref{tab:boundary-fit}.
\begin{equation}
S_B(T,h_x)-S_B(0,h_x)\simeq
\begin{cases}
\displaystyle A\frac{T}{h_x^\nu}+B\frac{T^q}{h_x^{\nu q}},
 & \Delta<1/2,\\[8pt]
\displaystyle \frac{T}{h_x^\nu}
\left[A\ln\!\left(\frac{h_x^\nu}{T}\right)+B\right],
 & \Delta=1/2,\\[8pt]
\displaystyle A\frac{T^q}{h_x^{\nu q}}+B\frac{T}{h_x^\nu}
+C\frac{T^{2q}}{h_x^{2\nu q}},
 & \Delta>1/2,\quad\Delta\ne\cos(\pi/5),\\[8pt]
\displaystyle A\frac{T^{1/2}}{h_x^{\nu/2}}+B\frac{T}{h_x^\nu}+C\frac{T}{h_x^\nu}\ln\!\left(\frac{h_x^\nu}{T}\right),
 & \Delta=\cos(\pi/5).
\end{cases}
\label{eq:boundary-fit}
\end{equation}

\begin{table}[!t]
\centering
\normalsize
\setlength{\tabcolsep}{6pt}
\renewcommand{\arraystretch}{1.15}
\begin{tabular}{crrrcc}
\hline
$\Delta$ & \multicolumn{1}{c}{$A$} & \multicolumn{1}{c}{$B$} & \multicolumn{1}{c}{$C$} & $q$ & $\nu$ \\
\hline
$0.45$ & $1.107008$ & $-1.027158$ & --- & $1.083679$ & $2.847798$ \\
$\cos(\pi/3)$ & $0.08247672$ & $0.06532859$ & --- & --- & $3.002540$ \\
$0.55$ & $0.9505037$ & $-0.9000252$ & $0.01476704$ & $0.918122$ & $3.181267$ \\
$\cos(\pi/4)$ & $0.1696714$ & $-0.1815140$ & $0.07397331$ & $2/3$ & $4.004822$ \\
$\cos(\pi/5)$ & $0.07616770$ & $-0.02938039$ & $-0.01529577$ & $1/2$ & $5.007685$ \\
$\cos(\pi/6)$ & $0.04409164$ & $0.03083856$ & $-0.04299608$ & $2/5$ & $6.010802$ \\
\hline
\end{tabular}
\caption{Coefficients and exponents of the fits in Eq.~\eqref{eq:boundary-fit} for the six anisotropies studied. The zero-temperature entropy $S_B(0,h_x)$ is taken from the nonzero-field branch of Eq.~\eqref{boundary:eq:zero-temperature-boundary-entropy} of the main text. The exponent $\nu$ is obtained from a power-law fit to the independently extracted $r(h_x)$. A dash denotes a parameter not used in the corresponding fit.}
\label{tab:boundary-fit}
\end{table}

The numerical results support a leading linear correction for $\Delta<1/2$, a logarithmically enhanced linear correction at $\Delta=1/2$, and a leading fractional-power correction for $\Delta>1/2$. For the anisotropies with a power-law term $T^q$, the numerical data are consistent with the fit forms in Eq.~\eqref{eq:boundary-fit} using $q=2\gamma/(\pi-\gamma)$, where $\gamma=\arccos\Delta$. At $\Delta=\cos(\pi/5)$, the leading $T^{1/2}$ term is accompanied by a subleading $T\ln(1/T)$ correction in the fitted form. The coefficient of this logarithmic term varies by less than $0.7\%$ across the eight temperature windows tested.

In terms of the rescaled temperature $x=T/r(h_x)$, the fitting windows are $[7.19\times10^{-12},10^{-8}]$, $[8.00\times10^{-12},10^{-9}]$, $[9.06\times10^{-12},10^{-9}]$, $[1.60\times10^{-15},2\times10^{-11}]$, $[3.20\times10^{-15},4\times10^{-12}]$, and $[6.41\times10^{-15},5\times10^{-13}]$, in the order of Table~\ref{tab:boundary-fit}. For each anisotropy, let $[x_{\min},x_{\max}]$ denote the rescaled fitting window listed above. At each field $h_x$, the corresponding temperature interval is $[r(h_x)x_{\min},\,r(h_x)x_{\max}]$, where $r(h_x)$ is the independently extracted relative temperature scale.

The maximum absolute differences between the fitted expressions and the numerical results over these temperature windows are $4.12\times10^{-7}$, $1.31\times10^{-7}$, $3.36\times10^{-7}$, $7.54\times10^{-7}$, $4.97\times10^{-6}$, and $1.21\times10^{-5}$, respectively, across all six fields.

\FloatBarrier
\section{Numerical results with a boundary impurity}
\label{supp:contents:10}
\label{impurity:supp:numerical-checks}

\subsection{Fourier and contour calculations for the impurity chain}
\label{guide:e1}

\begin{figure}[!t]
\centering
\includegraphics[width=0.95\textwidth]{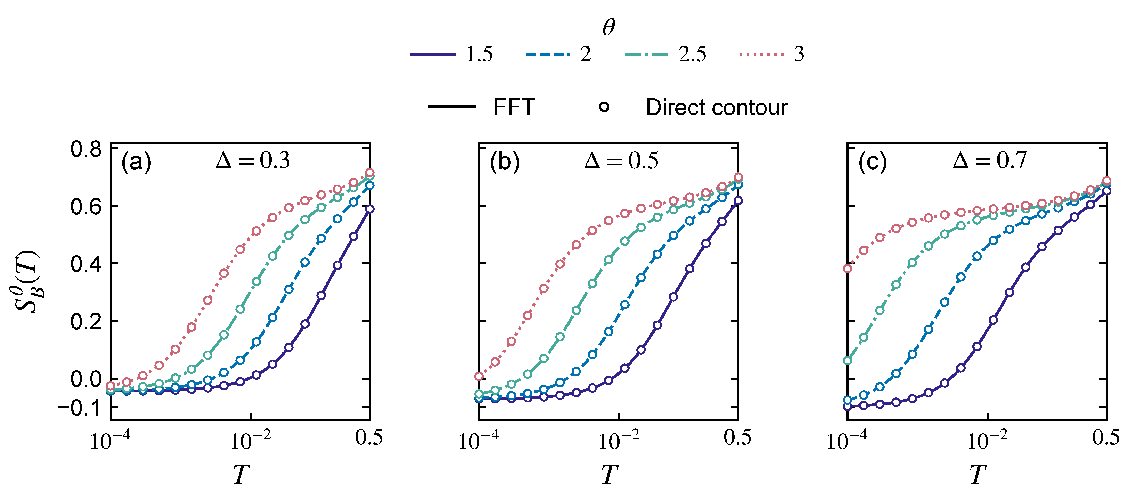}
\caption{Numerical verification of the boundary entropy $S_B^\theta=S_{\mathrm{open}}+S_\theta$ at zero boundary magnetic fields for (a) $\Delta=0.3$, (b) $\Delta=0.5$, and (c) $\Delta=0.7$. The impurity parameters are $\theta=1.5,2,2.5,3$; increasing $\theta$ weakens the antiferromagnetic impurity exchange. Lines connect 49 Fourier evaluations per curve, and open circles show 17 direct-contour evaluations at shared temperatures over $10^{-4}\le T\le0.5$. The two results overlap on the plotted scale. The temperature axis is logarithmic, and the entropy axis is linear. No vertical offsets or additional bulk subtraction are applied.}
\label{impurity:fig:impurity_fft_direct}
\end{figure}

At zero boundary magnetic fields, the boundary entropies $S_B^\theta=S_{\mathrm{open}}+S_\theta$ obtained from the Fourier formulation are in excellent agreement with those from direct contour calculations (figure~\ref{impurity:fig:impurity_fft_direct}). The Fredholm determinant contribution and its temperature derivative are included in both calculations. For $\Delta=0.3,0.5,0.7$ and $\theta=1.5,2,2.5,3$, we compare the two methods at 204 combinations of anisotropy, impurity parameter, and temperature over $10^{-4}\le T\le0.5$. The maximum absolute difference between the two results is $1.1\times10^{-14}$. When the integration step, contour height, real-axis cutoff, and FFT resolution are varied, the boundary entropy changes by at most $2.1\times10^{-12}$, indicating that the numerical results are stable.

\subsection{Low-temperature entropy of a free end}
\label{impurity:supp:open-fit}
At zero boundary magnetic fields, we determine the fit parameters by fitting the numerical entropy at 31 temperatures over $10^{-7}\le T\le10^{-4}$ to Eq.~\eqref{impurity:eq:open-fit}, with $S_{\mathrm{open}}(0)$ fixed to the exact zero-field value in Eq.~\eqref{boundary:eq:zero-temperature-boundary-entropy}. The exponent $\tilde q$ is fitted independently for $\Delta=0.3$ and $0.7$. The resulting parameters are listed in Table~\ref{impurity:tab:open-fit}.
\par
\par
\begin{figure}[!t]
\centering
\includegraphics[width=0.95\textwidth]{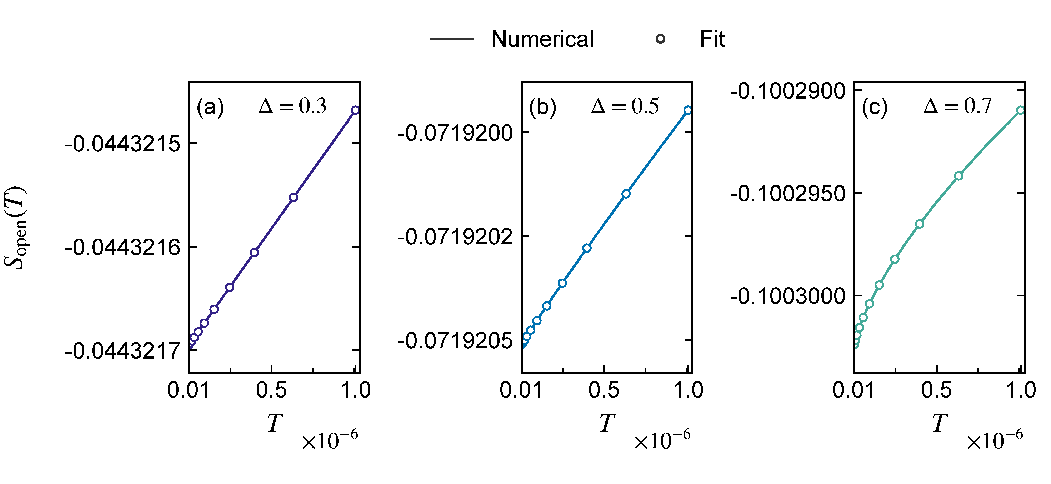}
\caption{Low-temperature test of the fits to the entropy of a single free end at zero field for (a) $\Delta=0.3$, (b) $\Delta=0.5$, and (c) $\Delta=0.7$. Solid lines connect numerical values of $S_{\mathrm{open}}(T)$; open circles show the fitted expressions in Eq.~\eqref{impurity:eq:open-fit} evaluated with the fixed parameters in Table~\ref{impurity:tab:open-fit} and the exact zero-temperature entropy in Eq.~\eqref{boundary:eq:zero-temperature-boundary-entropy}. The comparison covers $10^{-8}\le T\le10^{-6}$, including temperatures below the fitting interval $10^{-7}\le T\le10^{-4}$, without additional fitting. Both axes are linear; vertical ranges differ between panels.}
\label{impurity:fig:open-boundary-fit}
\end{figure}

Figure~\ref{impurity:fig:open-boundary-fit} compares the fitted expressions with numerical results over $10^{-8}\le T\le10^{-6}$, without additional fitting. The points below $T=10^{-7}$ test the low-temperature extrapolation. At the 21 computed temperatures, the maximum absolute differences are $1.84\times10^{-13}$, $3.20\times10^{-13}$, and $9.48\times10^{-11}$ for $\Delta=0.3,0.5,0.7$, respectively.
\par

\par

\FloatBarrier
\subsection{Boundary entropy on the antiferromagnetic branch}
\label{guide:e3}
\begin{figure}[!t]
\centering
\includegraphics[width=0.95\textwidth]{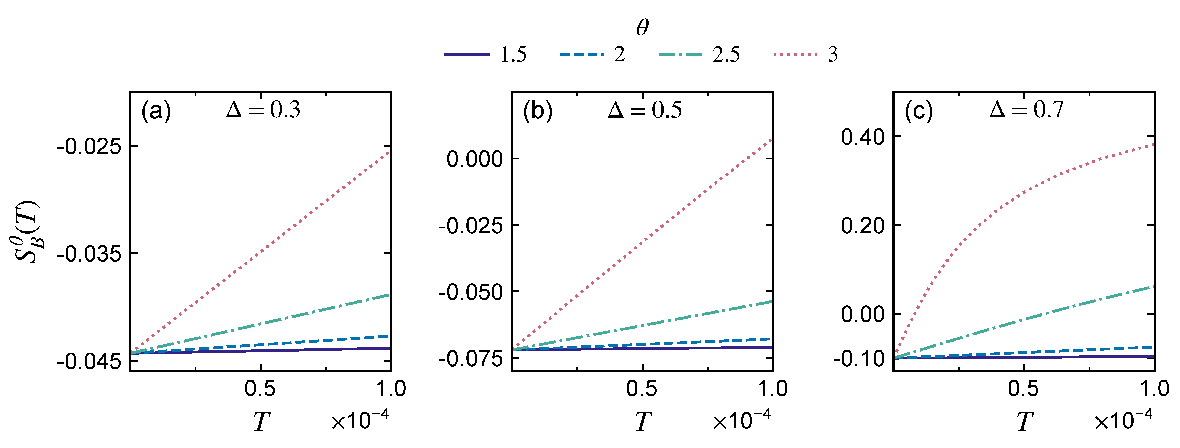}
\caption{Coupling dependence of the low-temperature boundary entropy $S_B^\theta(T)=S_{\mathrm{open}}(T)+S_\theta(T)$ at zero boundary magnetic fields for (a) $\Delta=0.3$, (b) $\Delta=0.5$, and (c) $\Delta=0.7$. Lines connect 41 Fourier results per curve for $\theta=1.5,2,2.5,3$ over $10^{-8}\le T\le10^{-4}$. Increasing $\theta$ weakens the antiferromagnetic impurity exchange and enhances the thermal entropy increase. Both axes are linear; vertical ranges differ between panels. The axis origin does not represent a computed $T=0$ point.}
\label{impurity:fig:impurity_af_lowT}
\end{figure}

At zero boundary magnetic fields, the low-temperature increase in $S_B^\theta$ becomes more pronounced as $\theta$ increases for all three anisotropies (figure~\ref{impurity:fig:impurity_af_lowT}). Larger $\theta$ corresponds to weaker antiferromagnetic impurity coupling. The curves are nearly linear over the displayed interval for $\Delta=0.3$ and $0.5$, while pronounced curvature develops at $\Delta=0.7$ for $\theta=3$. Since the contribution from a free end is independent of $\theta$, the differences between impurity couplings originate entirely from the impurity contribution.

\begin{figure}[!t]
\centering
\includegraphics[width=0.90\textwidth]{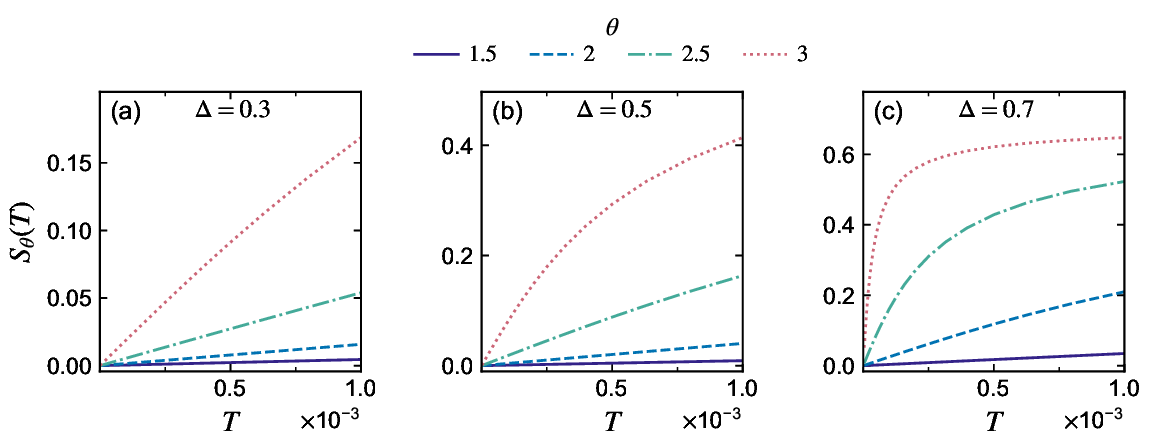}
\caption{impurity entropy before temperature rescaling for (a) $\Delta=0.3$, (b) $\Delta=0.5$, and (c) $\Delta=0.7$, at zero boundary magnetic fields. Curves show $S_\theta(T)=S_B^\theta(T)-S_{\mathrm{open}}(T)$ for $\theta=1.5,2,2.5,3$, evaluated at the same temperatures within each panel. The temperature intervals are $5.012\times10^{-7}\le T\le10^{-3}$, $10^{-6}\le T\le10^{-3}$, and $3.981\times10^{-6}\le T\le10^{-3}$, with 34, 31, and 25 Fourier points per curve, respectively. No temperature rescaling or fitting is applied. Both axes are linear; vertical ranges differ between panels. The axis origin does not represent a computed $T=0$ point.}
\label{impurity:fig:impurity_af_unscaled}
\end{figure}

Subtracting the entropy of a free end at the same temperature isolates the impurity contribution, $S_\theta(T)=S_B^\theta(T)-S_{\mathrm{open}}(T)$. Figure~\ref{impurity:fig:impurity_af_unscaled} shows the impurity entropy $S_\theta$ as a function of temperature before rescaling. At fixed anisotropy and temperature, increasing $\theta$ enhances the impurity entropy, with pronounced curvature developing at larger $\Delta$ and $\theta$. At each anisotropy, the low-temperature impurity entropy curves nearly collapse onto a single curve when plotted against $r(\theta)T$ (figure~\ref{impurity:fig:impurity_af_scaling}).

\FloatBarrier
\section{XX and XXX limits of the homogeneous chain}
\label{supp:contents:9}
\label{supp:sec:limiting-cases}

Throughout, we take $h_{x,L}>0$ and $h_{x,R}>0$; zero-field expressions are understood as limits from positive fields.
\subsection{XX model}
\label{boundary:sec:xx-model}

We set $\theta=0$ in Eq.~\eqref{main:eq:hamiltonian} to recover the homogeneous open chain.
At the XX point, $\Delta=0$ and $\gamma=\pi/2$, the QTM kernel vanishes, giving
\begin{equation}
\varphi(\lambda)=0,\qquad \mathfrak a(\lambda)=\exp\!\left[-\frac{4i}{T\sinh(2\lambda)}\right].
\label{boundary:eq:xx-auxiliary}
\end{equation}
The Fredholm operators vanish as well, so that $\det(1-\widehat H^\pm)=1$.
This reduction is exact at arbitrary temperature and boundary field.
For independent transverse boundary magnetic fields and $h_{z,L}=h_{z,R}=0$, the Hamiltonian becomes \cite{Qiao2026XX,Nepomechie2001XX}
\begin{equation}
H_{\mathrm{XX}}=\sum_{j=1}^{L-1}(\sigma_j^x\sigma_{j+1}^x+\sigma_j^y\sigma_{j+1}^y)
+h_{x,L}\sigma_1^x+h_{x,R}\sigma_L^x.
\label{boundary:eq:xx-hamiltonian}
\end{equation}
The corresponding one-end problem can also be obtained from the boundary-defect model of Ref.~\cite{Tang2025XX}.
Fixing the conserved impurity spin component $\sigma_0^x=+1$ in the coupling $J\sigma_0^x\sigma_1^x$, with $J>0$, gives a transverse field
$h_x=J>0$ at the first site. We retain the single-boundary convention
\[
F_L(T)=Lf(T)+F_{B,L}(T,h_{x,L})+F_{B,R}(T,h_{x,R})+o(1).
\]
For the contour evaluation, we set $\beta_L=\beta_R=0$ and
$h_{x,s}=i/\sinh\alpha_s>0$, $s=L,R$, allowing complex $\alpha_s$ to represent positive transverse fields.
We use a counterclockwise rectangular contour with horizontal edges $\operatorname{Im}\nu=\pm c$ and vertical edges
$\operatorname{Re}\nu=\pm R$, where
\begin{equation}
0<c<\frac\pi4,\qquad R>\frac12\operatorname{arsinh}\frac4{\pi T}.
\label{boundary:eq:xx-contour}
\end{equation}
Boundary poles must not lie on the contour. Contributions from enclosed boundary poles are included in the free-energy series given below.

We use the infinite-product representation of the cosine and differentiate with respect to $T$ at fixed $h_{x,s}$.
The resulting meromorphic integrands are evaluated by residues. The integration constant is fixed by
$F_{B,s}(T,h_{x,s})\to0$ as $T\to\infty$ at fixed $h_{x,s}$. This gives
\begin{equation}
F_{B,s}(T,h_{x,s})=T\sum_{n=0}^{\infty}
\ln\left[\frac{2r_n}{(1+r_n)[1+\tfrac12h_{x,s}^2(r_n-1)]}\right],
\qquad s=L,R,
\label{boundary:eq:xx-exact-free-energy}
\end{equation}
with
\begin{equation}
r_n=\sqrt{1+\frac{16}{\pi^2T^2(2n+1)^2}}.
\label{boundary:eq:xx-series-parameters}
\end{equation}
The series converges for $T>0$ and arbitrary positive $h_{x,L},h_{x,R}$, and has a well-defined zero-field limit. Equation~\eqref{boundary:eq:xx-exact-free-energy} agrees with the single-end result obtained by specializing the free energy of Ref.~\cite{Qiao2026XX} to a purely transverse field.
The two-end contribution is therefore
\[
\begin{aligned}
&F_{B,L}(T,h_{x,L})+F_{B,R}(T,h_{x,R})\\
&\quad=T\sum_{n=0}^{\infty}\ln\left[
\frac{4r_n^2}{(1+r_n)^2[1+\tfrac12h_{x,L}^2(r_n-1)][1+\tfrac12h_{x,R}^2(r_n-1)]}\right].
\end{aligned}
\]
Taking the negative temperature derivative of Eq.~\eqref{boundary:eq:xx-exact-free-energy} at fixed $h_{x,s}$ and then taking the zero-field limit gives the entropy of one free end
\begin{equation}
S_B(T,0)=\sum_{n=0}^{\infty} \left[\frac{r_n-1}{r_n^2}-\ln\frac{2r_n}{1+r_n}\right].
\label{boundary:eq:xx-zero-field-entropy}
\end{equation}
The transverse-field correction, tending to zero as $h_{x,s}\to0^+$, is
\begin{equation}\begin{aligned}
S_{B,s}(T,h_{x,s})-S_B(T,0)
=\sum_{n=0}^{\infty}\left[
\ln[1+\tfrac12h_{x,s}^2(r_n-1)]
-\frac{h_{x,s}^2(r_n^2-1)}{r_n[2+h_{x,s}^2(r_n-1)]}\right].
\end{aligned}
\label{boundary:eq:xx-field-entropy}
\end{equation}

At zero field, the low-temperature expansions are
\begin{equation}
F_B(T,0)=1-\frac2\pi-\frac\pi{48}T^2+O(T^4),
\label{boundary:eq:xx-zero-field-low-temperature-free-energy}
\end{equation}
\begin{equation}
S_B(T,0)=\frac\pi{24}T+O(T^3).
\label{boundary:eq:xx-zero-field-low-temperature-entropy}
\end{equation}

These agree with the free-fermion result in Ref.~\cite{SirkerBortz2006}, after accounting for the Pauli-matrix normalization and the
single-boundary convention. For fixed $h_{x,s}>0$,
\begin{equation}
F_{B,s}(T,h_{x,s})=E_B(h_{x,s})+\frac{\ln2}{2}T
-\frac\pi{24h_{x,s}^2}T^2+O(T^4),
\label{boundary:eq:xx-low-temperature-free-energy}
\end{equation}
\begin{equation}
S_{B,s}(T,h_{x,s})=-\frac{\ln2}{2}+\frac\pi{12h_{x,s}^2}T+O(T^3),
\label{boundary:eq:xx-low-temperature-entropy}
\end{equation}
where $E_B(h_{x,s})=F_{B,s}(0,h_{x,s})$. Thus,
\begin{equation}
S_B(0,0)=0,\qquad S_{B,s}(0,h_{x,s}>0)=-\frac{\ln2}{2}.
\label{boundary:eq:xx-zero-temperature-entropy}
\end{equation}
Equation~\eqref{boundary:eq:xx-zero-temperature-entropy} shows that the zero-temperature and zero-field limits of the single-end entropy do not commute.
For weak fields, the low-temperature expansions in eqs.~\eqref{boundary:eq:xx-low-temperature-free-energy} and \eqref{boundary:eq:xx-low-temperature-entropy} are valid for $T\ll h_{x,s}^{2}$.
Each end is treated separately when one field tends to zero.

\subsection{XXX model}
\label{boundary:sec:xxx-model}

We again set $\theta=0$ in Eq.~\eqref{main:eq:hamiltonian}.
The isotropic limit of the homogeneous chain is obtained by taking $\gamma\to0^+$, so that
$\Delta=\cos\gamma\to1$, with the following rescaling:
\begin{equation}
\lambda_{\mathrm{XXZ}}\to\gamma\lambda_{\mathrm{XXX}},\qquad
\alpha_s\to i\gamma\widetilde\alpha_s,\qquad s=L,R.
\label{boundary:eq:limit-88}
\end{equation}
Here $\widetilde\alpha_s$ denotes the fixed parameter of the XXX limit, defined by
$\alpha_s/(i\gamma)\to\widetilde\alpha_s$. For transverse boundary magnetic fields, we set $\beta_L=\beta_R=0$, giving
\begin{equation}
h_{x,s}=\frac1{\widetilde\alpha_s}>0,\qquad h_{z,s}=0,\qquad s=L,R.
\label{boundary:eq:limit-89}
\end{equation}
The free boundary at either end is recovered as $\widetilde\alpha_s\to+\infty$.
The Hamiltonian becomes
\begin{equation}
H_{\mathrm{XXX}}=\sum_{j=1}^{L-1}
[\sigma_j^x\sigma_{j+1}^x+\sigma_j^y\sigma_{j+1}^y+\sigma_j^z\sigma_{j+1}^z-1]
+h_{x,L}\sigma_1^x+h_{x,R}\sigma_L^x.
\label{boundary:eq:limit-90}
\end{equation}
The bulk field remains zero, and we retain the single-boundary convention
\[
F_L=Lf+F_{B,L}+F_{B,R}+o(1).
\]
The auxiliary function satisfies \cite{PozsgayRakos2018}
\begin{equation}
\ln\mathfrak a(\lambda)={}\frac2{T\lambda(\lambda+i)} +\int_{\mathcal C}\frac{d\nu}{2\pi}\, \widetilde\varphi(\lambda-\nu)\ln[1+\mathfrak a(\nu)],
\label{boundary:eq:xxx-nlie}
\end{equation}
where $\widetilde\varphi(u)=-2/(u^2+1)$. The counterclockwise contour is
\begin{equation}
\mathcal C=(\mathbb R-i\kappa)\cup(\mathbb R+i\kappa), \qquad 0<\kappa<\frac12,
\end{equation}
with logarithms continued consistently along $\mathcal C$.
For $\lambda=x+iy$, the fixed-contour representation requires $|y\pm1|>\kappa$
to avoid additional shifted-pole terms. This condition concerns the kernel poles; the driving term remains singular at
$\lambda=0,-i$. The Fredholm operators are
\begin{equation}
(\widehat H^\pm_{\mathrm{XXX}}g)(x)={} \int_{\mathcal C}\frac{du}{2\pi}\, \frac{\mathfrak a(u)}{1+\mathfrak a(u)} \times\frac{\widetilde\varphi(x-u)\pm \widetilde\varphi(x+u)}2\,g(u).
\label{boundary:eq:xxx-operators}
\end{equation}
At zero field, the boundary free energy reads \cite{PozsgayRakos2018}
\begin{equation}
F_B(T,0)={}\frac T2\ln2 -T\oint_{\mathcal C}\frac{d\nu}{2\pi i} \left[\frac1{2\nu}+\frac1{2\nu+i}\right] \ln[1+\mathfrak a(\nu)] -\frac T2\ln\frac{\det(1-\widehat H^+_{\mathrm{XXX}})} {\det(1-\widehat H^-_{\mathrm{XXX}})}.
\label{boundary:eq:xxx-zero-free-energy}
\end{equation}
Since the auxiliary function and Fredholm operators are independent of the boundary field, the finite-field result can
be expressed separately for each end as
\begin{equation}
\resizebox{0.96\linewidth}{!}{$\displaystyle
F_{B,s}(T,h_{x,s})-F_B(T,0)
={}h_{x,s}+T\oint_{\mathcal C}\frac{d\nu}{2\pi i}
\frac{\ln[1+\mathfrak a(\nu)]}{\nu+i/h_{x,s}}
-T\delta_{-i/h_{x,s}}\ln[1+\mathfrak a(-i/h_{x,s})],\qquad h_{x,s}>0.
$}
\label{boundary:eq:xxx-field-free-energy}
\end{equation}
Here $\delta_z$ equals unity inside $\mathcal C$ and zero outside.
The boundary pole at $\nu=-i/h_{x,s}$ lies inside the contour for $h_{x,s}>1/\kappa$ and on its lower edge at equality. For a given field, $\kappa$ can be chosen so that the contour avoids the pole.
The zero-field result is recovered as $h_{x,s}\to0^+$.

To access low temperatures, we introduce the auxiliary functions
\begin{equation}
b(x)=\mathfrak a(x+i/2),\qquad \bar b(x)=\mathfrak a^{-1}(x-i/2),\qquad x\in\mathbb R,
\end{equation}
with $B(x)=1+b(x)$ and $\bar B(x)=1+\bar b(x)$.
Solving the linear terms in Fourier space and transforming back yields \cite{Klumper1998,KlumperJohnston2000}
\begin{equation}
\ln b(x)={}-\frac{2\pi}{T\cosh(\pi x)} +\int_{-\infty}^{\infty}k(x-y)\ln B(y)\,dy -\lim_{\epsilon\to0^+}\int_{-\infty}^{\infty} k(x-y+i-i\epsilon)\ln\bar B(y)\,dy,
\label{boundary:eq:xxx-fourier-b}
\end{equation}
\begin{equation}
\ln\bar b(x)={}-\frac{2\pi}{T\cosh(\pi x)} +\int_{-\infty}^{\infty}k(x-y)\ln\bar B(y)\,dy -\lim_{\epsilon\to0^+}\int_{-\infty}^{\infty} k(x-y-i+i\epsilon)\ln B(y)\,dy,
\label{boundary:eq:xxx-fourier-bbar}
\end{equation}
where
\begin{equation}
k(x)=\frac1{2\pi}\int_{-\infty}^{\infty} \frac{e^{ikx}}{1+e^{|k|}}\,dk.
\end{equation}
These equations retain the rapidity and energy normalization of the contour equation.
In these equations, the shifted convolutions are evaluated at $x\pm i(1-\epsilon)$ in the limit $\epsilon\to0^+$.
The nonlinear integral equations for $b$ and $\bar b$ are solved iteratively to calculate the boundary free energy.
For the XXX chain with a transverse field $h_x$ at the left end and a free right end, the boundary entropy is given by
\begin{equation}
S_B(T)=-\left.\frac{\partial F_{B,L}(T,h_x)}{\partial T}\right|_{h_x}.
\label{boundary:eq:limit-100}
\end{equation}
The temperature derivative acts both upon explicit and implicit temperature dependence, including that of the auxiliary function and the Fredholm determinants.
At fixed $T>0$, the two single-boundary contributions add in the thermodynamic limit.
Setting $h_{x,L}=h_{x,R}$ recovers the identical-field formulas.

\begin{figure}[!t]
\centering
\includegraphics[width=0.85\textwidth]{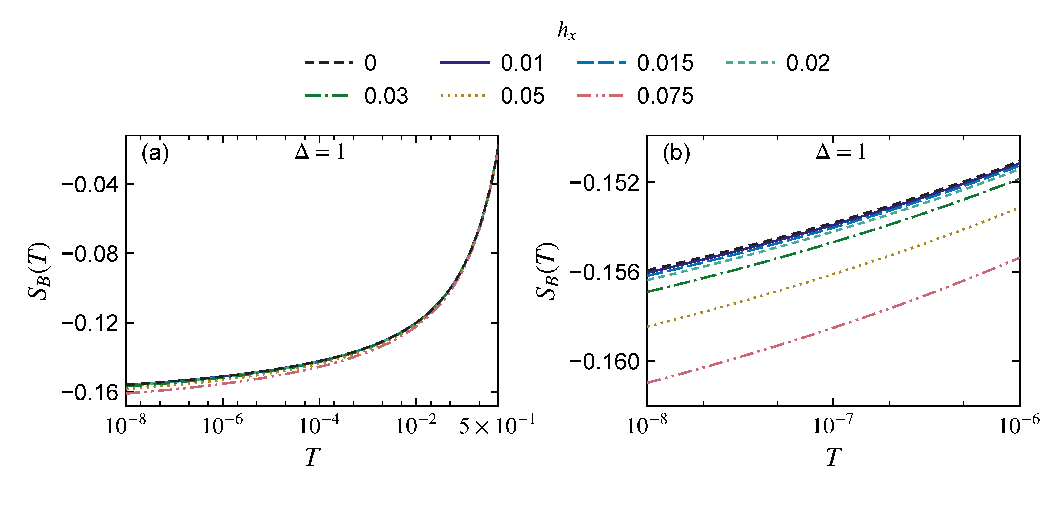}
\caption{Left-boundary entropy $S_B(T)$ of the XXX chain with a transverse field $h_x$ at the left end and a free right end. The $y$ and $z$ components of the boundary magnetic fields vanish at both ends. The black dashed curve denotes the entropy of a single free end at $h_x=0$. Panels (a) and (b) show $10^{-8}\le T\le0.5$ and $10^{-8}\le T\le10^{-6}$, respectively. The temperature axes are logarithmic, and the entropy axes are linear with different ranges.}
\label{boundary:fig:xxx-entropy}
\end{figure}

The black dashed curve in figure~\ref{boundary:fig:xxx-entropy} gives the entropy of a single free end at $h_x=0$. The field dependence is most apparent in the low-temperature panel [figure~\ref{boundary:fig:xxx-entropy}(b)], where $S_B(T)$ decreases with increasing $h_x$ at fixed temperature. Even at zero field, $S_B(T)$ varies visibly over this interval.

\par

\par

\FloatBarrier

\end{document}